\documentclass[aps,prd,superscriptaddress,nofootinbib]{revtex4-2}
\def\letter{0}
\pdfoutput=1 
\usepackage{epsfig}
\usepackage{epstopdf}
\usepackage{graphicx}
\usepackage{ifthen}
\usepackage{ulem}
\usepackage{subcaption}
\usepackage{booktabs}
\usepackage{array}
\usepackage{makecell}
\usepackage{amsmath}
\usepackage[psamsfonts]{amssymb}
\usepackage{siunitx}
\usepackage{microtype}
\usepackage{euscript}
\usepackage{latexsym}
\usepackage[arrow,matrix,curve]{xy}
\usepackage[hypertexnames=false]{hyperref}
\usepackage{etoolbox}
\hypersetup{
    colorlinks=true,
    linkcolor=blue,
    filecolor=magenta,   
    citecolor=black,   
    urlcolor=cyan,
    }

\newskip\humongous \humongous=0pt plus 1000pt minus 1000pt

\newif\ifdtup

\def\hsp{,\hspace{.7cm}}

\def\fc#1#2 {\frac{n}{q}#1\frac{n}{q}#2}

\renewcommand{\cos}{\textrm{cos}}
\renewcommand{\sin}{\textrm{sin}}

\renewcommand{\sinh}{\textrm{sinh}}
\renewcommand{\cosh}{\textrm{cosh}}
\renewcommand{\tanh}{\textrm{tanh}}

\def\exp#1{\hbox{\rm exp}\left[#1\right]}

\renewcommand{\theequation}{\arabic{section}.\arabic{equation}}
\renewcommand{\(}{\begin{equation}}
\renewcommand{\)}{end{equation} \vspace{-.05in}\linebreak}

\newcounter{saveeqn}
\newcounter{savealpheqn}

\newcommand{\alpheqn}{\setcounter{saveeqn}{\value{equation}}%
  \stepcounter{saveeqn}\setcounter{equation}{0}%
  \renewcommand{\theequation}{\mbox{\arabic{section}.\arabic{saveeqn}
\alph{equation}}}
  \renewcommand{\)}{\end{equation}}}
\def\part#1{\frac{\partial}{\partial{#1}}}%
\def\group#1{\refstepcounter{equation}\setcounter{saveeqn}
 {\value{equation}}%
  \label{#1}\setcounter{equation}{0}%
\renewcommand{\theequation}{\mbox{\arabic{section}.\arabic{saveeqn}
\alph{equation}}}
  \renewcommand{\)}{\end{equation}}}
\newcommand{\reseteqn}{\setcounter{equation}{\value{saveeqn}}%
  \renewcommand{\theequation}{\arabic{section}.\arabic{equation}}%
  \renewcommand{\)}{\end{equation}}}

\newcommand{\aalpheqn}{\setcounter{saveeqn}{\value{equation}}%
  \stepcounter{saveeqn}\setcounter{equation}{0}%
  \renewcommand{\theequation}{\mbox{
        \Alph{subsection}.\arabic{saveeqn}\alph{equation}}}
   \renewcommand{\)}{\end{equation}}}
\newcommand{\areseteqn}{\setcounter{equation}{\value{saveeqn}}%
  \renewcommand{\theequation}{\Alph{subsection}.\arabic{equation}}%
  \renewcommand{\)}{\end{equation}}}

\renewcommand{\(}{\begin{equation}}
\renewcommand{\)}{\end{equation}}
\newcommand{\bea}{\begin{eqnarray}}
\newcommand{\eea}{\end{eqnarray}}
\renewcommand{\a}{\alpha}

\renewcommand{\sl}{{\sqrt{\lambda}}}

\newcommand{\cbp}{\mathop{\vtop{\ialign{##\crcr
   $\hfil\displaystyle{}\hfil$\crcr\noalign{\kern-13pt\nointerlineskip}
   \BIG{)}\hskip0pt\crcr\noalign{\kern3pt}}}}}
\newcommand{\pa}{\mathop{\vtop{\ialign{##\crcr

$\hfil\displaystyle{\oplus}\hfil$\crcr\noalign{\kern+1pt\nointerlineskip
}
   \hspace{.08in}$^{\alpha=0}$\hskip6pt\crcr\noalign{\kern3pt}}}}}
\renewcommand{\hsp}{,\hspace{.3in}}
\newcommand{\p}{^\prime}
\newcommand{\pp}{^{\prime\prime}}

\catcode`\@=11
\def\vereq#1#2{\lower3pt\vbox{\baselineskip1.5pt \lineskip1.5pt
\ialign{$\m@th#1\hfill##\hfil$\crcr#2\crcr\sim\crcr}}}
\catcode`\@=12

\renewcommand{\(}{\begin{equation}}
\renewcommand{\)}{\end{equation}}

\def\pin#1{\int \frac{d#1}{2\pi}}

\def\df{\mathcal{D}_{f}}

\newcommand{\beas}{\begin{eqnarray*}}
\newcommand{\eeas}{\end{eqnarray*}}

\newcommand{\bquo}{\begin{quote}}
\newcommand{\enqu}{\end{quote}}

\def\lim#1{\stackrel{\rm{lim}}{{}_{#1}}}

\newcommand{\g}{\mathfrak g}

\newcommand{\beq}{\begin{equation}}
\newcommand{\eeq}{\end{equation}}
\newcommand{\bal}{\begin{align}}
\newcommand{\eal}{\end{align}}

\newskip\humongous \humongous=0pt plus 1000pt minus 1000pt

\newif\ifdtup

\catcode`\@=11

\ifthenelse{\equal{\letter}{0}}{ 

\@addtoreset{equation}{section}
\def\theequation{\arabic{section}.\arabic{equation}}

\def\@normalsize{\@setsize\normalsize{15pt}\xiipt\@xiipt
\abovedisplayskip 14pt plus3pt minus3pt%
\belowdisplayskip \abovedisplayskip
\abovedisplayshortskip \z@ plus3pt%
\belowdisplayshortskip 7pt plus3.5pt minus0pt}

\def\small{\@setsize\small{13.6pt}\xipt\@xipt
\abovedisplayskip 13pt plus3pt minus3pt%
\belowdisplayskip \abovedisplayskip
\abovedisplayshortskip \z@ plus3pt%
\belowdisplayshortskip 7pt plus3.5pt minus0pt
\def\@listi{\parsep 4.5pt plus 2pt minus 1pt
      \itemsep \parsep
      \topsep 9pt plus 3pt minus 3pt}}

\relax

\def\section{\@startsection{section}{1}{\z@}{3.5ex plus 1ex minus  .2ex}{2.3ex plus .2ex}{\large\bf}}

\def\thesection{\arabic{section}}
\def\thesubsection{\arabic{section}.\arabic{subsection}}

\def\appendix{\setcounter{section}{0}
 \def\thesection{Appendix \Alph{section}}
 \def\thesubsection{\Alph{section}.\arabic{subsection}}
 \def\theequation{\Alph{section}.\arabic{equation}}}
\renewcommand{\theequation}{\arabic{section}.\arabic{equation}}

}{
\renewcommand{\theequation}{\arabic{equation}}

} 

\makeatletter
\renewcommand{\p@subsection}{}
\renewcommand{\frontmatter@abstractheading}{%
    \begingroup
    \centering
    \par
    \endgroup
}

\renewcommand{\frontmatter@preabstractspace}{12pt}

\renewcommand{\frontmatter@abstractfont}{%
    \normalsize
    \parindent1em\relax
    \adjust@abstractwidth
}
\makeatother

\begin{document}
\title{Quantum Stokes and Anti-Stokes Scattering on Christ--Lee Kinks}

\author{Kehinde Ogundipe}
\affiliation{Alikhanyan National Laboratory (Yerevan Physics Institute), 2 Alikhanyan Brothers Street, Yerevan 0036, Armenia}

\author{Jarah Evslin}
\affiliation{Institute of Modern Physics, NanChangLu 509, Lanzhou 730000, China}

\affiliation{University of the Chinese Academy of Sciences, YuQuanLu 19A, Beijing 100049, China}

\author{Danial Saadatmand}
\affiliation{Alikhanyan National Laboratory (Yerevan Physics Institute), 2 Alikhanyan Brothers Street, Yerevan 0036, Armenia}


\begin{abstract}
\vspace{0.25em}

\noindent
We calculate the scattering amplitudes for the Stokes and anti-Stokes scattering of mesons off of the kinks of the Christ--Lee model with deformation parameter $\epsilon$. It is known that decreasing $\epsilon$ introduces additional localized internal shape modes in the kink's excitation spectrum. Here, we show that these modes generate distinct Stokes scattering channels, each characterized by its own kinematic threshold and transition probability. In the large $\epsilon$ limit, our results reproduce the known Stokes and anti-Stokes probabilities of the reflectionless $\phi^4$ kink. At finite $\epsilon$, the reflective nature of the Christ-Lee kink modifies the inelastic transition amplitudes through the reflected continuum component. In particular, the low-momentum suppression of the continuum eigenfunctions at nonresonant thresholds leads to a suppression of the effective three-point vertices, overcoming the usual inverse-momentum phase-space enhancement and removing the leading-order threshold divergence characteristic of the reflectionless $\phi^4$ kink.

\end{abstract}












{
\maketitle
}{}


\section{Introduction}

Topological kinks constitute an important class of nonperturbative excitations in relativistic scalar field theories, providing a useful framework for investigating the interactions between localized field configurations and propagating fluctuations \cite{Manton, Christ}. Among such theories, the $\phi^6$ model has attracted considerable attention because of its richer vacuum structure, distinct topological sectors, and nontrivial scattering dynamics compared with the conventional $\phi^4$ double-well model. Extensive investigations of kink–antikink interactions in $\phi^6$ theories have revealed resonance windows, multibounce collisions, and intricate energy-transfer mechanisms \cite{Dorey, Gani, Weigel, Moradi, Adam, Adam2}. In particular, resonant scattering can occur even when the isolated kink does not possess an internal vibrational mode, owing to collective excitations associated with the kink–antikink configuration \cite{Dorey, Weigel, Adam}. Studies of deformed and noncanonical $\phi^6$ models have further demonstrated that changes in the scalar potential can significantly modify the kink profile, the linearized fluctuation spectrum, and the resulting scattering dynamics \cite{Moradi2, Takyi}. These developments highlight the central role of localized and continuum excitations in understanding soliton interactions and motivate further investigations of their behavior at the quantum level.

A particularly interesting realization of the $\phi^6$ theory is provided by the parametric Christ-Lee (CL) model \cite{Christ}, which admits a continuous deformation of the kink configuration through a dimensionless parameter $\epsilon$ \cite{Demi,Dorey2}. Unlike the conventional $\phi^4$ kink, the CL kink exhibits a deformation-dependent structure and fluctuation spectrum. As $\epsilon$ decreases, the kink develops a two-component structure associated with increasingly separated subkinks, while additional localized vibrational modes can emerge below the continuum threshold \cite{Demi,Dorey2}. In the small-$\epsilon$ regime, the number of such internal modes can become arbitrarily large \cite{Demi}. The dynamical consequences of this structure have been explored through classical kink collisions, where subkink interactions, radiation emission, and oscillon production lead to a rich scattering phenomenology \cite{Dorey2}. Related investigations of modified CL models have further emphasized the sensitivity of kink solutions and their localized excitations to the structure of the scalar potential \cite{Hahne}. An important consequence is that the CL theory provides a tunable system in which the number, frequencies, and spatial profiles of internal modes can be varied continuously, allowing the relationship between the fluctuation spectrum and meson–kink interactions to be examined systematically.

The bound-state spectrum and continuum scattering properties of kink backgrounds are also essential ingredients in their quantum description. Quantum corrections to soliton energies in scalar field theories, including $\phi^6$ models, have been investigated using spectral methods, phase shifts, and numerical approaches \cite{Alonso, Weigel2}. The interplay between localized modes and continuum excitations has additionally been explored through spectral-wall phenomena, in which the behavior of a discrete mode near the continuum threshold can significantly influence soliton dynamics \cite{Adam3, Evslin}. Interactions between incident radiation and kink backgrounds have also been shown to produce nontrivial momentum transfer, positive and negative radiation pressure, and energy exchange between propagating and localized excitations \cite{Forgacs,Roman,Saadatmand.2024,Saadatmand.2026}. These phenomena demonstrate that the dynamics of a kink depend not only on its classical configuration but also on the structure of the associated fluctuation operator. In contrast to the reflectionless Pöschl–Teller potential of the standard $\phi^4$ kink, the linearized fluctuation potential of the CL kink is generally reflective. Consequently, continuum meson states contain reflected and transmitted components with momentum and deformation-dependent amplitudes and phases. Such features can influence the interaction matrix elements connecting continuum mesons with localized kink excitations and provide an additional mechanism through which the deformation parameter may affect inelastic scattering.

The quantum description of these interactions requires a systematic treatment of fluctuations around the nonperturbative kink background. Semiclassical quantization and perturbative expansions have long provided a foundation for studying quantum solitons, their excitation spectra, and corrections to kink masses \cite{Dashen, Goldstone, Faddeev, Gervais2}. In particular, the collective-coordinate method \cite{Christ, Gervais1} promotes classical moduli to quantum degrees of freedom while separating them from the remaining fluctuations, although its implementation becomes increasingly cumbersome at higher orders \cite{Boya}. Hamiltonian truncation has been used to study low-energy spectra in scalar field theories, including the spontaneously broken phase of the two-dimensional $\phi^4$ model \cite{Rychkov}. Quantum corrections to static kink masses have also been calculated using Hamiltonian methods \cite{Cahill, Evslin2}. An alternative method developed in Ref.~\cite{Graham} computes one-loop renormalized interface energies using scattering data and conventional renormalization techniques, with finite-energy sum rules providing consistency relations. More recently, linearized soliton perturbation theory (LSPT) has provided a framework for constructing quantum kink states and studying their interactions with mesons \cite{Evslinj}. Applications of this formalism include calculations of kink form factors, spontaneous meson emission from excited kinks, and meson multiplication in kink–meson scattering \cite{Guo2022, Evslin5, Evslin6}. Of particular relevance is quantum Stokes and anti-Stokes scattering, in which an incident meson exchanges energy with a localized vibrational excitation of the kink \cite{Evslin7}. In Stokes scattering \cite{Evslin7}, the incident meson excites an internal shape mode, resulting in an outgoing meson with reduced energy. Conversely, anti-Stokes scattering involves the de-excitation of an initially excited shape mode, transferring energy to the outgoing meson. General expressions for the leading-order forward and backward scattering amplitudes and probabilities have been derived within linearized kink perturbation theory, with explicit analytical results obtained for the reflectionless $\phi^4$ kink \cite{Evslin7}. 


The study of quantum inelastic scattering has subsequently been extended to domain-wall strings and kink configurations possessing more than one internal mode \cite{Guo, Guo2}. Related investigations of elastic kink–meson scattering have revealed a connection between resonant features of the scattering amplitude and the spectrum of unstable kink excitations \cite{Ogundipe}, while numerical studies of wave-packet propagation have further contributed to understanding meson interactions with nontrivial scalar backgrounds \cite{Abdelhady}. These developments establish the broader applicability of quantum kink perturbation theory beyond the simplest single-shape-mode example. Nevertheless, the parametric CL $\phi^6$ theory presents a distinct problem because, unlike the reflectionless kinks considered in previous studies \cite{Evslin7, Guo2}, its continuum scattering is generally reflective. The nonzero reflection introduces additional contributions to the scattering amplitudes, including interference between different asymptotic wave components. The deformation parameter $\epsilon$ also affects the internal-mode spectrum and continuum scattering properties, leading to changes in the excitation thresholds and interaction matrix elements. Although the general quantum Stokes and anti-Stokes formalism is already established \cite{Evslin7}, its application to the reflective continuum and deformation-dependent spectrum of the CL kink requires a model-specific numerical investigation. This provides the principal motivation for the present work.

The central question addressed here is how the deformation-dependent internal-mode spectrum and continuum reflection of the CL $\phi^6$ kink influence quantum Stokes and anti-Stokes meson scattering. More specifically, we investigate how variations in $\epsilon$ modify the number and excitation frequencies of localized modes, the kinematically accessible inelastic channels, and the associated scattering probabilities. We also examine the role of the reflected and transmitted continuum components in the cubic transition amplitudes, with particular attention to their relative phases and possible interference effects. A further question is whether the numerical scattering probabilities approach the established analytical $\phi^4$ results as the CL potential tends to its $\phi^4$ limit. 


In this work, we investigate quantum Stokes and anti-Stokes scattering of mesons off CL kinks within linearized kink perturbation theory. Through this analysis, we aim to characterize how the tunable fluctuation spectrum and continuum reflectivity of CL kinks govern quantum inelastic meson–kink interactions. We find that the deformation-dependent spectral properties of the fluctuation operator qualitatively modify the threshold behavior of Stokes scattering. At nonresonant thresholds, the low-momentum suppression of the continuum eigenfunctions leads to effective three-point vertices that vanish with the outgoing momentum. This suppression overcomes the inverse-momentum phase-space enhancement, resulting in a vanishing leading-order Stokes scattering probability at threshold, in contrast to the divergent behavior in the exact reflectionless $\phi^4$ limit.

The remainder of this paper is organized as follows. Sec.~\ref{LSPT} presents the perturbative formalism and the cubic interaction vertices. Sec.~\ref{exsez} introduces the parametric CL $\phi^6$ model and the numerical determination of its bound and continuum fluctuation modes. In Sec.~\ref{Sec:Numerics} we formulate the Stokes and anti-Stokes scattering probabilities. Finally, Sec.~\ref{conl} summarizes our results and discusses their physical implications.

\section{Linearized Soliton Perturbation Theory (LSPT)}
\label{LSPT}
We review the LSPT used for quantum meson-kink scattering \cite{Evslin7, Evslinj}. This section establishes the general formalism and its application to the parametric CL $\phi^6$ model follows in Sec.~\ref{exsez}.

\subsection{Kink Hamiltonian}

Consider a real scalar field $\phi(x)$ and its conjugate momentum $\pi(x)$ in $(1+1)$ dimensions, with Schr\"odinger-picture Hamiltonian
\beq
 H = \int dx \mathcal{H}(x),\qquad
 \mathcal{H}(x) = : \left[\frac{1}{2}\pi^2(x) + \frac{1}{2}\bigl(\partial_x\phi(x)\bigr)^2 + \frac{1}{\lambda}V\left(\sqrt{\lambda} \phi(x)\right)\right]:.
 \label{defH}
\eeq
Here, $V$ denotes the scalar potential with degenerate minima and $\lambda$ is the coupling constant. The notation $:\cdots:_a$ denotes normal-ordering with respect to the creation and annihilation operators of plane waves in the vacuum sector. This prescription places all creation operators to the left of the annihilation operators and removes the corresponding contractions, thereby eliminating the ultraviolet divergences associated with these contractions in the quantum theory. 


Let $\phi(x) = f(x)$ be a solution corresponding to a static classical kink interpolating between two degenerate minima $f_{-} = f(-\infty)$ and $f_{+} = f(+\infty)$. It obeys the classical equation of motion
\beq
-f\pp (x) + \frac{1}{\sqrt{\lambda}} V^{(1)}\left(\sqrt{\lambda}f(x)\right) = 0 \label{cal}
\eeq
where the derivatives of the potential are always taken with respect to its full argument,
\beq
V^{(n)}(y) \equiv \frac{d^n V(y)}{dy^n} \hsp y = \sqrt{\lambda} \phi.
\eeq
The squared masses of elementary fluctuations in the two asymptotic vacua are therefore
\beq
m^2_{\pm} = V^{(2)}\left(\sqrt{\lambda} f(\pm \infty)\right).
\eeq
For the present construction we restrict to equal positive vacuum curvatures,
\beq
m^2_{-} = m^2_{+} \equiv m^2 > 0, 
\label{eqm}
\eeq
so that mesons on either side of the kink share the asymptotic dispersion $\omega_k = \sqrt{m^2 + k^2}$. Degeneracy of the classical vacuum energies alone does not
require equal curvatures. If the asymptotic masses differ, the quantum vacuum-
energy corrections on the two sides do not coincide and the kink will begin to accelerate in this case \cite{Weigel.2019}. The CL kink studied in Sec.~\ref{exsez} satisfies Eq.(\ref{eqm}) by its reflection symmetry. In (1 + 1) dimensions the relevant dimensionless perturbative coupling is $\lambda / m^2.$

The conventional vacuum Fock basis is constructed from small fluctuations about a spatially homogeneous vacuum. A kink, however, interpolates between distinct vacua as $x \to \pm\infty $ and cannot be described as a small perturbation about either one. To formulate perturbation theory around this nontrivial background, we introduce the displacement operator
\beq
\df = \exp{-i \int dx f(x) \pi(x)}.
\label{eq:dispOps}
\eeq
This operator shifts the Schrödinger-picture field operator by the classical kink profile $f(x)$,
\beq
\df^{\dagger} \phi(x) \df = \phi(x) + f(x),
\qquad
\df^{\dagger} \pi(x) \df = \pi(x).
\label{disp_action}
\eeq
The corresponding kink Hamiltonian is defined to be
\beq
H\p = \df^{\dagger} H \df.
\label{kink_ham}
\eeq

The kink Hamiltonian $H\p$ is useful because any eigenvector
\beq
H\p|\Psi\rangle=E|\Psi\rangle \label{hpe}
\eeq
yields an eigenvector of the defining Hamiltonian
\beq
H\df|\Psi\rangle=E\df|\Psi\rangle.
\eeq
Perturbative solutions $|\Psi\rangle$ of Eq.~(\ref{hpe}) correspond to nonperturbative Hamiltonian eigenstates $\df|\Psi\rangle$, namely kinks with possibly excited shape modes and finite numbers of perturbative mesons.  In short, the problem of finding nonperturbative kink eigenstates of the Hamiltonian is reduced to that of finding perturbative eigenstates of $H\p$, a problem to which we now turn.

The classical kink background is incorporated into the Hamiltonian, and the remaining field operators describe quantum fluctuations about that background. Expanding in powers of these fluctuations yields
\beq
H\p = Q_0 + H\p_{1} + H\p_{2}+ H\p_{3} + \cdots \hsp H\p_{1} = 0,
\label{Hprime_expan}
\eeq
where the linear term vanishes by Eq.~(\ref{cal}). The leading term is the classical kink energy,
\beq
Q_{0} = \int dx \left[\frac{1}{2} f\p(x)^2 + \frac{1}{\lambda} V(\sqrt{\lambda}f(x))\right].
\label{q0}
\eeq
Following Ref.~\cite{Evslin2}, we retain the notation $\phi(x)$ and $\pi(x)$ for the Schrödinger-picture field and conjugate momentum operators. The
classical profile $f(x)$ is already incorporated into $H\p$, so $\phi(x)$ denotes the
fluctuation field about the kink in the following expressions. The quadratic
part of $H\p$ is
\beq
H\p_{2} = \frac{1}{2}\int dx : \left[\pi^2(x) + \left(\partial_x\phi(x)\right)^2 + W_f(x)\phi^2(x) \right]:,
\label{quadratic_kink_hamiltonian}
\eeq
where the position-dependent fluctuation potential is
\beq
W_f(x) = V^{(2)}\left(\sqrt{\lambda}f(x)\right).
\label{fluctuation_potential_general}
\eeq
Thus, $H\p_{2}$ describes free fluctuations in the inhomogeneous kink background, rather than free plane waves in a homogeneous vacuum.  At fixed mass scale, the
classical kink energy $Q_0$ is of order $\lambda^{-1}$, the quadratic term $H\p_{2}$ is of order $\lambda^{0}$, and the cubic interaction $H\p_{3}$ is of order $\sqrt{\lambda}$. To identify the quantum excitations that enter the inelastic processes, we first determine the eigenmodes of the differential operator associated with Eq.~(\ref{quadratic_kink_hamiltonian}). Their spectrum and quantization are developed in Sec.~\ref{quants} and the cubic couplings between these modes are then obtained in Sec.~\ref{cubic}.

\subsection{Fluctuation Modes and Their Quantization}
\label{quants}

The quadratic Hamiltonian in Eq.~(\ref{quadratic_kink_hamiltonian}) determines the spectrum of small oscillations about the static kink. To obtain this spectrum, we consider a nearby classical field configuration
\beq
\phi(t, x) = f(x) + \mathfrak{g}(t, x),
\eeq
where $\mathfrak{g}(t, x)$ is an infinitesimal fluctuation about the kink. Retaining terms linear in $\mathfrak{g}(t, x)$ in the field equation, equivalently using Hamilton’s equations generated by $H\p_{2}$, gives
\beq
\left[\partial_t^2 - \partial_x^2 + W_f(x)\right]\mathfrak{g}(t, x) = 0.
\label{her}
\eeq 
For a fluctuation with harmonic time dependence, we take
\beq
\mathfrak{g}(t, x) = e^{-i \omega_{\alpha}t} \mathfrak{g}_{\alpha}(x),
\label{ansatz}
\eeq 
where the real part represents a physical real-valued perturbation. Substitution into Eq.~(\ref{her}) yields the Sturm–Liouville eigenvalue equation
\beq
\mathfrak{L}_f \mathfrak{g}_{\alpha}(x) = \omega_{\alpha}^2 \mathfrak{g}_{\alpha}(x) \hsp 
\mathfrak{L}_f = -\partial_x^2 + W_f(x).
\eeq
Here $W_f(x) = V^{(2)}\left(\sqrt{\lambda}f(x)\right)$, as defined in Eq.~(\ref{fluctuation_potential_general}). The time dependence in Eq.~(\ref{ansatz}) is introduced only to determine the spatial fluctuation modes. The quantum field and momentum operators used below remain in the Schrödinger picture.

The modes are classified by their frequencies. Translational invariance
gives a zero mode
\beq
 g_B(x) = -\frac{f'(x)}{\sqrt{Q_0}} \hsp \omega_B=0.
\label{zeromode}
\eeq
Depending  on the kink potential, there may also be normalizable discrete shape modes $\mathfrak{g}_{S_n}(x)$ satisfying $0 < \omega_{S_n} < m$. Above the continuum threshold, meson scattering modes $\mathfrak{g}_k(x)$ are labelled by their asymptotic momentum $k$ and obey $\omega_k = \sqrt{m^2 + k^2}$, where the common mass $m$ is defined in Eq.~(\ref{eqm}). The shape-mode label $n$ is retained because the CL kink studied in Sec.~\ref{exsez} can possess more than one localized internal excitation.

We adopt the phase and normalization conventions of Ref.~\cite{Evslin2}:
\beq
\int dx \mathfrak{g}_{k}(x) \mathfrak{g}_{k\p}^*(x) = 2\pi \delta(k-k\p) \hsp
\int dx \mathfrak{g}_{S_n}(x)\mathfrak{g}_{S_j}(x) = \delta_{nj} \hsp
\int dx |\mathfrak{g}_B(x)|^2 = 1.
\label{normal}
\eeq
The bound-state eigenfunctions are orthogonal to one another and to the continuum modes. These normalizations allow the quadratic Hamiltonian to be written as independent oscillators in the kink-sector Fock basis.

We write $B_{\alpha}^\ddagger = B_{\alpha}^\dagger / (2\omega_{\alpha})$ for $\alpha = S_n , k$. In the Schrödinger picture the field is expanded as
\beq
\phi(x) = \phi_0 \mathfrak{g}_{B}(x) + \sum_n\left(B_{S_n}^\ddagger + \frac{B_{S_n}}{2 \omega_{S_n}}\right)\mathfrak{g}_{S_n}(x) + \pin{k}\left(B_k^\ddagger + \frac{B_{-k}}{2\omega_k}\right)\mathfrak{g}_k(x)
\label{phi}
\eeq
with conjugate momentum
\beq
\pi(x) = \pi_0 \mathfrak{g}_B(x) + i\sum_n\left(\omega_{S_n}B_{S_n}^\ddagger - \frac{B_{S_n}}{2}\right)\mathfrak{g}_{S_n}(x) + i\pin{k}\left(\omega_kB_k^\ddagger - \frac{B_{-k}}{2}\right)\mathfrak{g}_k(x).
\label{pi}
\eeq
The nonzero canonical commutators are\bea
\left[\phi_0, \pi_0\right] = i \hsp
\left[B_{S_n}, B_{S_j}^\ddagger\right] = \delta_{nj} \hsp
\left[B_{k}, B_{k\p}^\ddagger\right] = 2\pi \delta(k-k\p).
\label{commute}
\eea
Inserting these into the quadratic Hamiltonian and using the commutation relations to move the creation operators $B^\ddagger$ to the left of the annihilation operators $B$, we obtain
\beq
H\p_{2} = Q_1 + \frac{\pi_0^2}{2} + \sum_n \omega_{S_n} B_{S_n}^\ddagger B_{S_n} + \pin{k}\omega_k B_k^\ddagger B_k.
\eeq
The $c$-number $Q_1$ is the one-loop correction to the kink mass of Ref.~\cite{Cahill}.  
Its explicit value is unnecessary for the leading inelastic transition matrix elements considered here. 

In the zero-total-momentum sector used for the leading-order construction, the kink ground state $|0\rangle_0$ satisfies 
\beq
\pi_0|0\rangle_0 = B_{S_n}|0\rangle_0 = B_k|0\rangle_0 = 0.
\eeq
Acting with $B_{S_n}^\ddagger$ or $B_k^\ddagger$ then creates a localized shape-mode quantum or a continuum meson, respectively. With these defined, we can now express the
leading interaction in the same normal-mode basis.

\subsection{General Cubic Interaction}
\label{cubic}

The leading interaction connecting one shape-mode quantum to two continuum meson modes is the cubic term in the kink Hamiltonian $H\p$ expansion,
\beq
H\p_{3} = \frac{\sqrt{\lambda}}{3!} \int dx V^{(3)} \left(\sqrt{\lambda} f(x)\right):\phi^3(x):.
\label{cubic1}
\eeq
The corresponding mode-coupling integral is
\beq
V_{S_n, k_2, k_1} = \int dx V^{(3)}\left(\sqrt{\lambda} f(x)\right) \mathfrak{g}_{S_n}(x) \mathfrak{g}_{k_2}(x) \mathfrak{g}_{k_1}(x).
\label{vertex}
\eeq
In the conventions of Eqs.~(\ref{phi}) to (\ref{commute}), the interaction term relevant to Stokes scattering is 
\beq
H_{I} = \frac{\sqrt{\lambda}}{2} \int \frac{dk_1}{2\pi}\frac{dk_2}{2\pi} \frac{V_{S_n, k_2, -k_1}}{\omega_{k_1}} B_{S_n}^\ddagger B_{k_2}^\ddagger  B_{k_1}
\eeq
The product $B_{S_n}^\ddagger B_{k_2}^\ddagger  B_{k_1}$ annihilates an incident meson and creates an outgoing meson together with an internal excitation of the kink (Stokes scattering). The Hermitian-conjugate term describes the corresponding de-excitation (anti-Stokes scattering). The vertex in Eq.~(\ref{vertex}) is the spatial overlap of the three fluctuation modes weighted by the cubic coupling. Because $H\p_3$ is of order $\sqrt{\lambda}$, these leading transition amplitudes scale as $\sqrt{\lambda}$ and their probabilities as $\lambda$, at fixed mass scale. Neither the explicit value of $Q_1$ nor higher-order vertices is required to evaluate these leading matrix elements.

\section{Parametric Christ-Lee \texorpdfstring{$\Phi^6$}{Phi6} Model} \label{exsez}
We now apply the general formalism reviewed in Sec.~\ref{LSPT} to the $\phi^6$ scalar field theory belonging to the Christ-Lee family of models, originally introduced by Christ and Lee \cite{Christ}
. The deformation parameter $\epsilon$ changes both the spatial structure of the kink and the spectrum of fluctuations about it. These two effects determine the bound and continuum modes entering the inelastic scattering amplitudes.  In this section, we determine the spectrum of normal modes, which has recently also been calculated in Ref.~\cite{Mulyanto}.  In the next section we will turn our attention to scattering.

\subsection{Parametric \texorpdfstring{$\Phi^6$}{Phi6} Kink}
\begin{figure}[htbp]
    \centering

    \begin{subfigure}{0.7\textwidth}
        \centering
        \includegraphics[width=\textwidth]{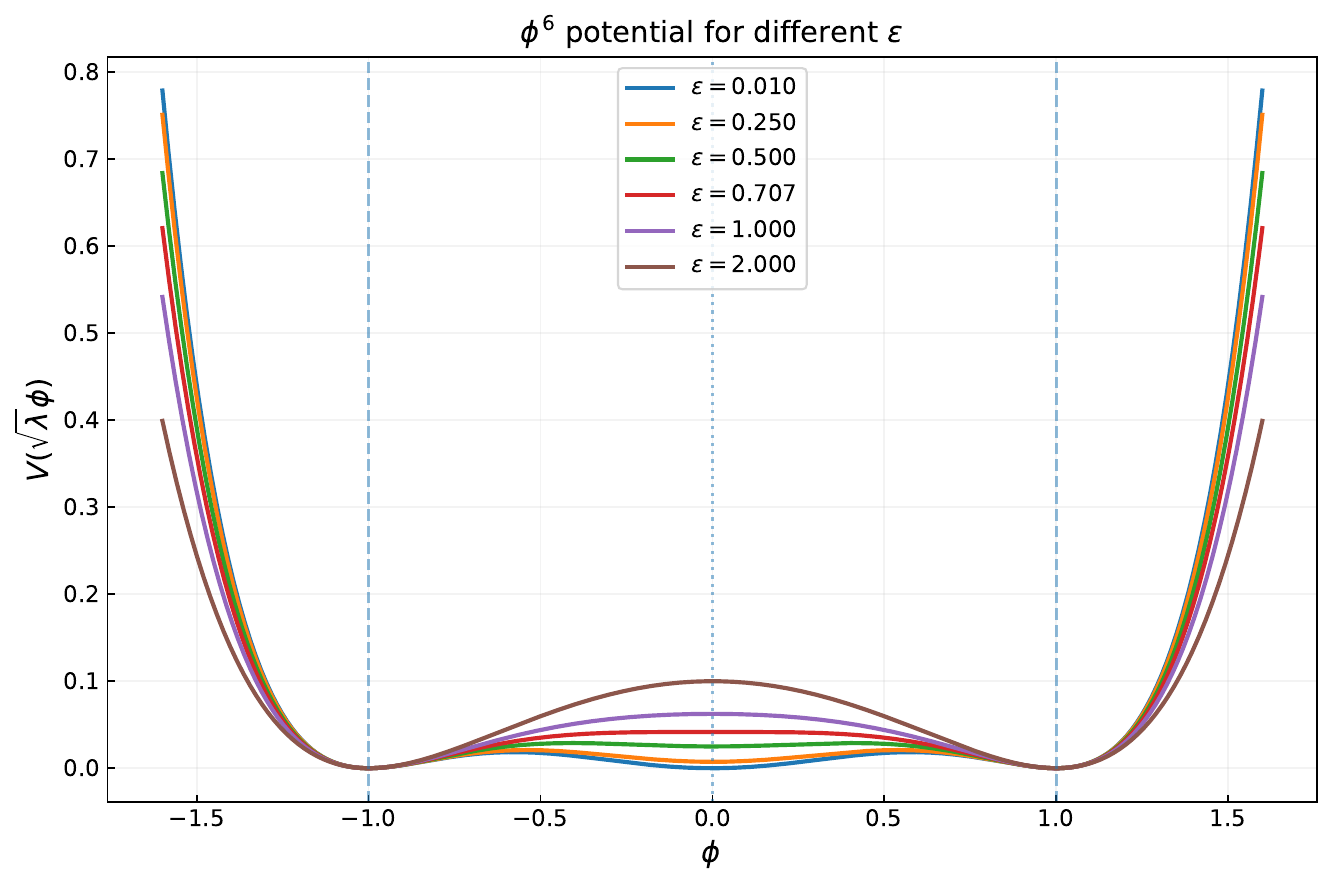}
        \caption{}
        \label{potential_fig}
    \end{subfigure}

    \vspace{0.6cm}

    \begin{subfigure}{0.7\textwidth}
        \centering
        \includegraphics[width=\textwidth]{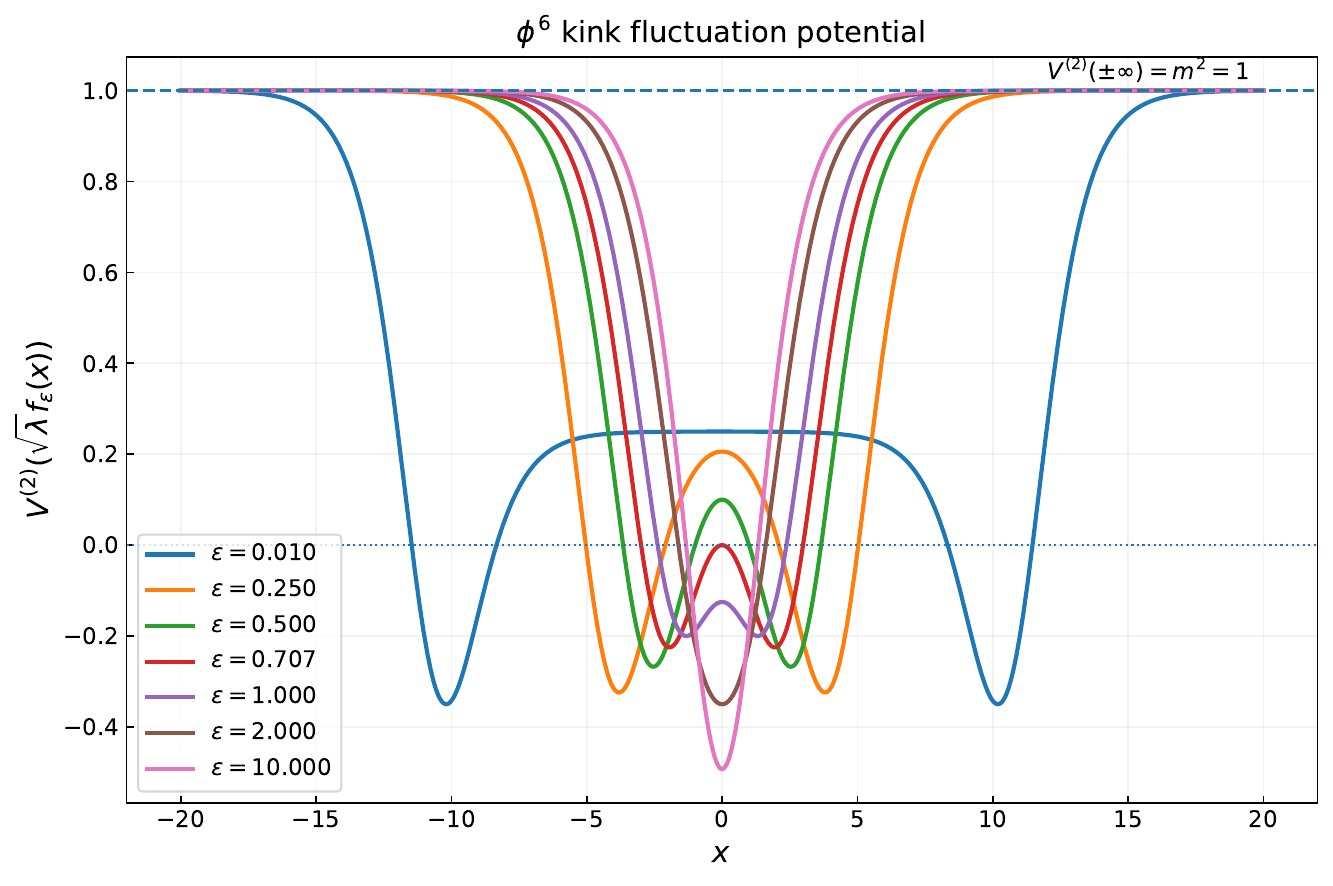}
        \caption{}
        \label{fluctuation_fig}
    \end{subfigure}

    \caption{
    (a) Numerically computed $\phi^6$ potential for different values of $\epsilon$.
    (b) Numerically computed $\phi^6$ kink fluctuation potential.
    }
    \label{fig:phi6_potential_and_fluctuation}
\end{figure}

Following the  conventions of Eq.~(\ref{defH}), the scalar potential is 
\beq \label{eq:phi6_potential}
\frac{1}{\lambda} V(\sqrt{\lambda} \phi(x))= \frac{1}{\lambda} \frac{1}{8 m^2 (1 + \epsilon^{2})} \left(\lambda \phi^2 + \epsilon^2 m^2\right) \left(\lambda \phi^2 - m^2\right)^2 \hsp \epsilon > 0,
\eeq
where $m$ fixes the vacuum meson mass, $\lambda$ is the coupling constant, and $\epsilon$ is a dimensionless deformation parameter. The potential possesses two degenerate minima at $\phi_{\pm} = \pm m/\sqrt{\lambda}$, with equal curvatures $V^{(2)}(\sqrt{\lambda}\phi_{\pm}) = m^2$, consistent with the equal mass condition in Sec.\ref{LSPT}. The variation of the potential with $\epsilon$ is illustrated in Fig.~\ref{potential_fig}. 

%

\begin{figure}[htbp]
\centering
\includegraphics[width=0.7\textwidth]{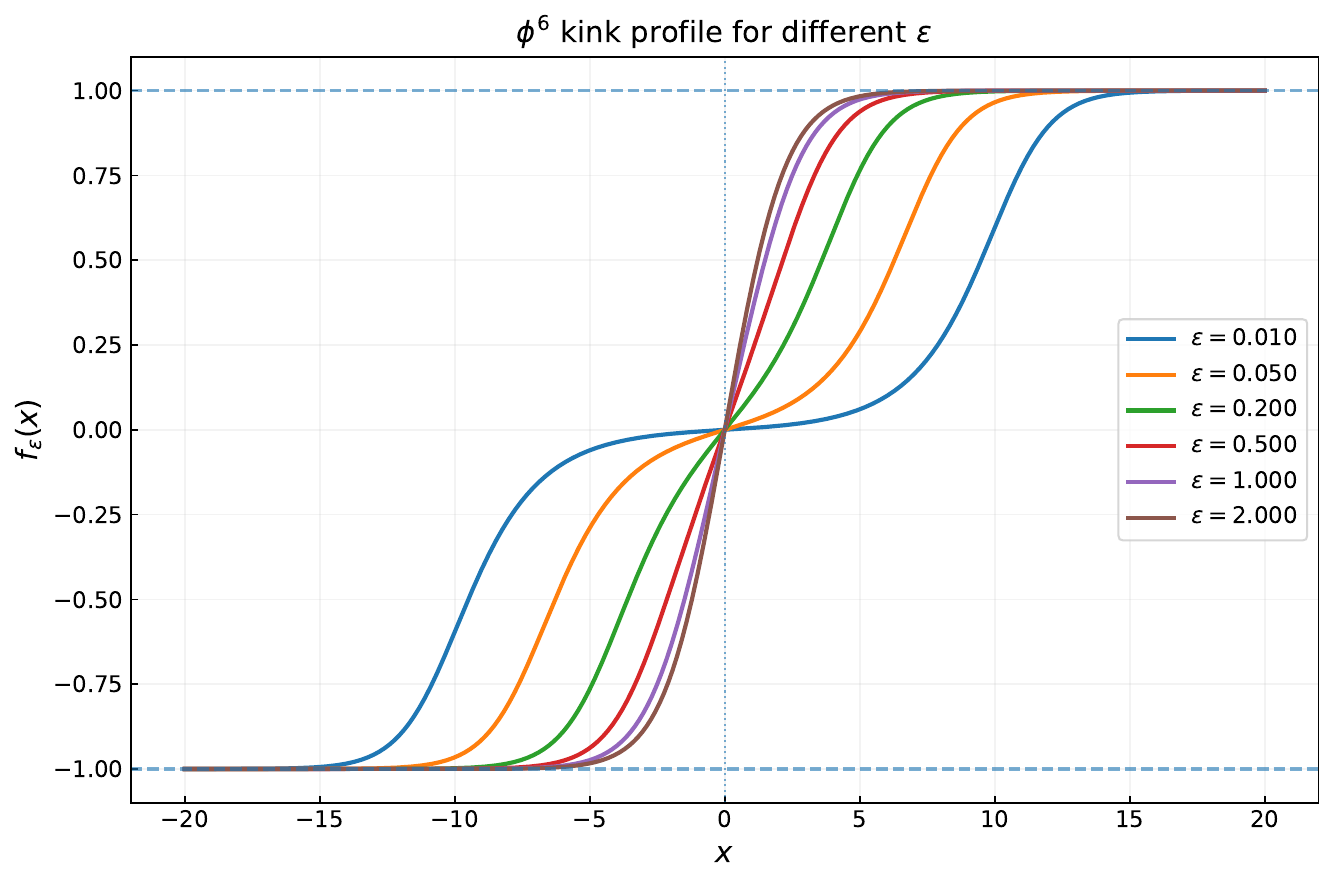}
\caption{Numerically computed $\phi^6$ kink profile for different $\epsilon$.}
\label{kink_profile}
\end{figure}

The corresponding static kink solution, interpolating between these minima, is
\beq
\phi(x) = f_{\epsilon}(x) = \frac{m}{\sqrt{\lambda}} \frac{\epsilon \tanh\left(m x / 2\right)}{\sqrt{1 + \epsilon^{2} - \tanh^2\left(m x / 2\right)}}.
\eeq
As illustrated in Fig.~\ref{kink_profile}, the kink profile changes continuously with the deformation parameter. For decreasing $\epsilon$, the solution develops a progressively broader, two-step structure associated with increasingly separated subkink-like transitions. In contrast, as $\epsilon\to\infty$, the kink and scalar potential of the parametric $\phi^6$ model reduce to the standard $\phi^4$ model counterparts:

\beq
\underset{\epsilon\to\infty}{\mathrm{lim}} f_{\epsilon}(x)
= \frac{m}{\sqrt{\lambda}}
\tanh\left(\frac{mx}{2}\right) \hsp
\underset{\epsilon\to\infty}{\mathrm{lim}} \frac{1}{\lambda}V
= \frac{\left(\lambda\phi^2 - m^2\right)^2}{8\lambda}.
\eeq
The large $\epsilon$ limit therefore connects the parametric $\phi^6$ model and the conventional $\phi^4$ theory.
It is worth noting that the resulting $\phi^4$ potential is equivalent to the double-well potential considered in Ref.~\cite{Evslin7}, although the two formulations employ different field and coupling conventions. Indeed, introducing the shifted field
\begin{equation}
\psi=\phi+\frac{m}{\sqrt{\lambda}},
\end{equation}
the limiting potential can be rewritten as
\begin{equation}
\frac{1}{\lambda}V(\sqrt{\lambda}\phi)
=
\frac{\lambda}{8}\psi^2
\left(\psi-\frac{2m}{\sqrt{\lambda}}\right)^2.
\end{equation}
Upon identifying the coupling constant of Ref.~\cite{Evslin7} as $\lambda'=\lambda/2$, this expression becomes
\begin{equation}
\frac{1}{\lambda}V(\sqrt{\lambda}\phi)
=
\frac{\psi^2}{4}
\left(\sqrt{\lambda'}\psi
-\sqrt{2}m\right)^2,
\end{equation}
which coincides with the $\phi^4$ double-well potential employed in Ref.~\cite{Evslin7}. The two formulations therefore have identical fluctuation spectra and scattering dynamics when their respective coupling normalizations are properly taken into account.

The classical kink solution's mass follows by substituting $f_{\epsilon}(x)$ into Eq.~(\ref{q0}), giving
\beq
Q_0(\epsilon) = \frac{m^3}{8\lambda}\left[2 - \epsilon^2 + \frac{\epsilon^2 (\epsilon^2 + 4)}{\sqrt{1 + \epsilon^2}} \operatorname{arsinh}\left(\frac{1}{\epsilon}\right)\right].
\eeq
In the large $\epsilon$ limit, this expression approaches $Q_0 = 2m^3 / 3\lambda$, as expected for the standard $\phi^4$ kink.



\subsection{Fluctuation Spectrum}
The normal fluctuation modes are solutions of the Sturm–Liouville eigenvalue equation, described in Sec.\ref{LSPT},
\beq
\left[-\frac{d^2}{dx^2} + U_\epsilon(x)\right]g_\a(x) = \omega_\a^2 g_\a(x),
\label{eigen}
\eeq
where the fluctuation potential is obtained by evaluating the second derivative of the scalar potential on the kink background,
\beq
U_{\epsilon}(x) = V^{(2)}(\sl f_{\epsilon}(x)).
\eeq
Defining 
\beq
D_{\epsilon}(x) = 1 + \epsilon^2 \cosh^2 \left(mx / 2\right),
\eeq
the fluctuation potential takes the explicit form
\beq
U_{\epsilon}(x) = m^2 - \frac{3 m^2 \left(\epsilon^2 + 3\right)}{2 D_{\epsilon}(x)} + \frac{15 m^2 \left(1 + \epsilon^2\right)}{4 D_{\epsilon}^2(x)}.
\eeq
It is even in $x$ and approaches $m^2$ at both spatial infinities. Thus, the continuum threshold remains $\omega^2 = m^2$ for every $\epsilon$, although the spatial form of the fluctuation potential changes substantially, as illustrated in Fig.~\ref{fluctuation_fig}.

Translation-invariance guarantees a zero-frequency bound state. With the normalization of Eq.~(\ref{zeromode}), it is
\beq
\g_B(x)=-\sqrt{2 m}\frac{\epsilon\left(1 + \epsilon^2\right) \cosh\left(mx / 2\right)}{\left[1 + \epsilon^2 \cosh^2 \left(mx / 2\right)\right]^{3/2}} \frac{1}{\sqrt{2 - \epsilon^2 + \frac{\epsilon^2 \left(\epsilon^2 + 4\right)}{\sqrt{1 + \epsilon^2}}\operatorname{arsinh}\left(\frac{1}{\epsilon}\right)}}
\eeq
The analytic zero mode expression provides a useful consistency check for the numerical solution of the fluctuation eigenvalue problem.

In addition to the translational zero mode, normalizable eigenfunctions $\mathfrak{g}_{S_n}(x)$ with $0 < \omega_{S_n}^{2} < m^2$ are the positive-frequency
internal shape modes. We define
\beq
N_{\mathrm{internal}}(\epsilon) = \#\left\{ n : 0<\omega_{S_n}^{2} < m^{2}\right\}.
\eeq
The translational zero mode is excluded from this count. The continuum solutions $\mathfrak{g}_k (x)$ have frequencies $\omega_k = \sqrt{m^2 + k^2}$ and are normalized using the conventions of Eq.~(\ref{normal}). Unlike the reflectionless $\phi^4$ limit, a generic CL kink's continuum normal modes include both reflected and transmitted components.

For each value of $\epsilon$, the bound-state frequencies are obtained by solving the numerical eigenvalue problem (\ref{eigen}) with asymptotically decaying boundary conditions. These boundary conditions allow us to resolve shallow internal modes whose frequencies lie extremely close to the continuum threshold, particularly the second internal mode at large values of $\epsilon$. The contributions from the exterior regions beyond the numerical domain are evaluated analytically using the asymptotic forms of the bound and continuum modes and are included in the bound-state normalisation and cubic interaction integrals. Table~\ref{phi6_internal_modes} reports the internal mode frequencies in units of $m$, together with the corresponding Stokes thresholds (see Sec.~\ref{Sec:Numerics}). Our numerical results are in agreement with the fluctuation spectrum reported in Ref.~\cite{Mulyanto}.

The leading interaction responsible for quantum Stokes and anti-Stokes scattering is the cubic term $H\p_3$ introduced in Eq.~(\ref{cubic1}). Its evaluation requires the third derivative of the scalar potential on the kink background which is given by
\beq
V^{(3)}\left(\sqrt{\lambda} f_{\epsilon}(x)\right) = \frac{3 m \epsilon \sinh\left(mx / 2\right)}{1 + \epsilon^2}\left[\frac{\epsilon^2 + 3}{\sqrt{D_{\epsilon}(x)}} - \frac{5\left(1 + \epsilon^2\right)}{D_{\epsilon}^{3/2}(x)}\right].
\eeq

\begin{table*}[htbp]
\centering
\caption{Number of positive-frequency internal modes, corresponding eigenfrequencies $\omega_{S_n}$, and Stokes thresholds $k_0^{\rm thr}$ for representative values of the deformation parameter $\epsilon$. The superscripts $(+)$ and $(-)$ denote even and odd parity of the corresponding internal-mode eigenfunctions, respectively. The translational zero mode is excluded from the mode count. All numerical results are presented in units where $m=1$.}

\label{phi6_internal_modes}

\renewcommand{\arraystretch}{1.1}

\resizebox{0.80\textwidth}{!}{
\begin{tabular}{cccc}
\toprule

$\epsilon$ &
$N_{\mathrm{internal}}$ &
$\omega_{S_n}$ &
$k_0^{\rm thr}$
\\

\midrule

$0.01$ & $8$ &
$\begin{array}{c}
0.0099976^{(-)},\;0.52544^{(+)},\\
0.59068^{(-)},\;0.67706^{(+)},\\
0.77119^{(-)},\;0.86445^{(+)},\\
0.94839^{(-)},\;0.99999273^{(+)}
\end{array}$
&
$\begin{array}{c}
0.14176,\;1.15195,\\
1.23704,\;1.34630,\\
1.46189,\;1.57358,\\
1.67219,\;1.73204
\end{array}$
\\

\midrule

$0.10$ & $5$ &
$\begin{array}{c}
0.09872^{(-)},\;0.58528^{(+)},\\
0.73217^{(-)},\;0.87535^{(+)},\\
0.98120^{(-)}
\end{array}$
&
$\begin{array}{c}
0.45516,\;1.23008,\\
1.41436,\;1.58649,\\
1.71031
\end{array}$
\\

\midrule

$0.30$ & $4$ &
$\begin{array}{c}
0.27793^{(-)},\;0.69986^{(+)},\\
0.88565^{(-)},\;0.99550^{(+)}
\end{array}$
&
$\begin{array}{c}
0.79567,\;1.37459,\\
1.59865,\;1.72685
\end{array}$
\\

\midrule

$0.50$ & $3$ &
$\begin{array}{c}
0.42272^{(-)},\;0.79512^{(+)},\\
0.96289^{(-)}
\end{array}$
&
$\begin{array}{c}
1.01199,\;1.49079,\\
1.68907
\end{array}$
\\

\midrule

$1/\sqrt{2}\simeq0.7071$ & $3$ &
$\begin{array}{c}
0.53554^{(-)},\;0.86603^{(+)},\\
0.99499^{(-)}
\end{array}$
&
$\begin{array}{c}
1.16528,\;1.57545,\\
1.72627
\end{array}$
\\

\midrule

$1.00$ & $2$ &
$\begin{array}{c}
0.64342^{(-)},\;0.92692^{(+)}
\end{array}$
&
$\begin{array}{c}
1.30416,\;1.64713
\end{array}$
\\

\midrule

$2.00$ & $2$ &
$\begin{array}{c}
0.78985^{(-)},\;0.98803^{(+)}
\end{array}$
&
$\begin{array}{c}
1.48445,\;1.71821
\end{array}$
\\

\midrule

$5.00$ & $2$ &
$\begin{array}{c}
0.85246^{(-)},\;0.99953^{(+)}
\end{array}$
&
$\begin{array}{c}
1.55936,\;1.73151
\end{array}$
\\

\midrule

$10.00$ & $2$ &
$\begin{array}{c}
0.86258^{(-)},\;0.99996877^{(+)}
\end{array}$
&
$\begin{array}{c}
1.57137,\;1.732014
\end{array}$
\\

\midrule

$20.00$ & $2$ &
$\begin{array}{c}
0.86516^{(-)},\;0.99999801^{(+)}
\end{array}$
&
$\begin{array}{c}
1.57443,\;1.732048
\end{array}$
\\

\midrule

$50.00$ & $2$ &
$\begin{array}{c}
0.86589^{(-)},\;0.999999949^{(+)}
\end{array}$
&
$\begin{array}{c}
1.57529,\;1.73205074
\end{array}$
\\

\midrule

$60.00$ & $2$ &
$\begin{array}{c}
0.86593^{(-)},\;0.999999975^{(+)}
\end{array}$
&
$\begin{array}{c}
1.57534,\;1.732050779
\end{array}$
\\

\bottomrule
\end{tabular}
}
\end{table*}

\begin{figure}[htbp]
\centering
\includegraphics[width=0.9\textwidth]{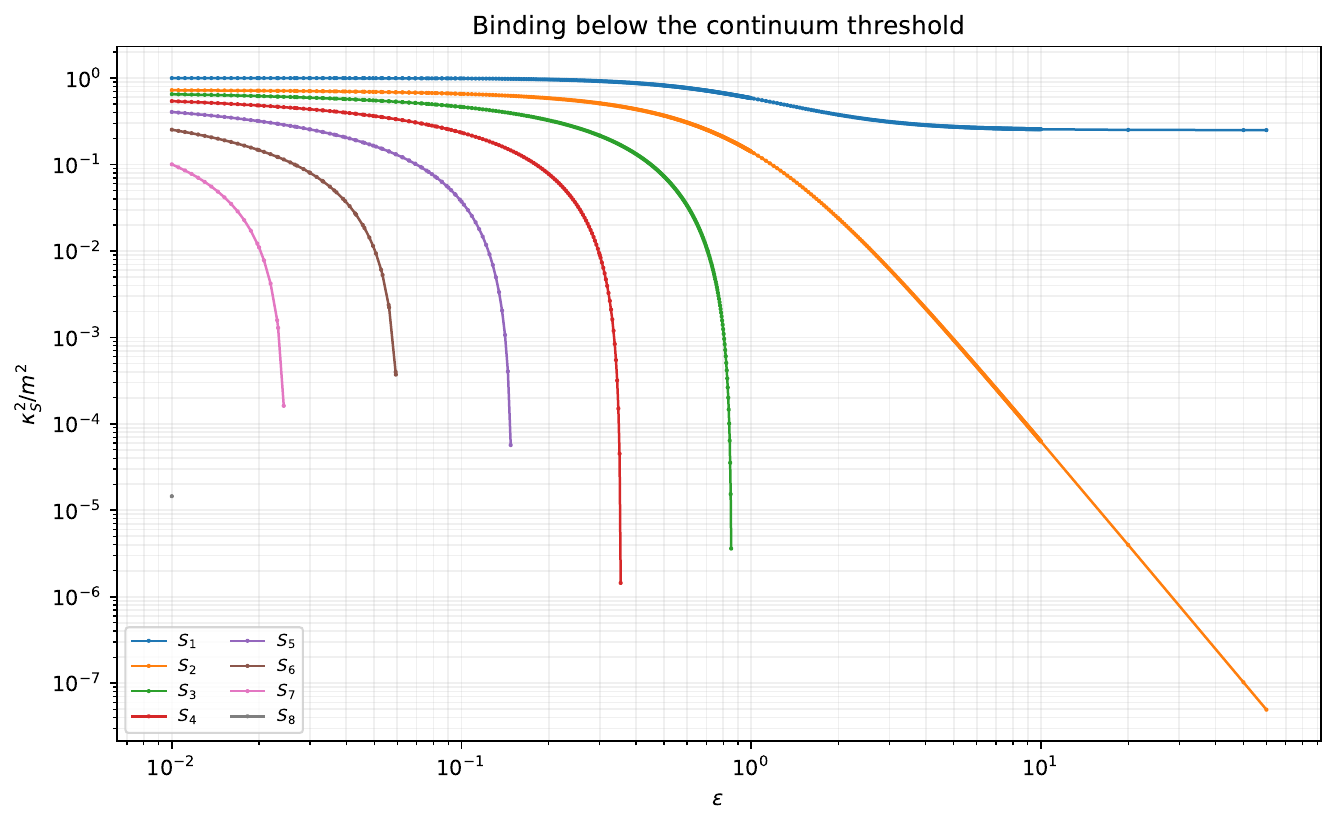}
\caption{Squared binding momenta $\kappa_{S_n}^{2}/m^{2}
=1-\omega_{S_n}^{2}/m^{2}$ of the positive-frequency internal modes as functions of the deformation parameter $\epsilon$, shown on logarithmic scales. The representation resolves shallow bound states close to the continuum threshold, particularly the second internal mode at large $\epsilon$.}
\label{fig:internal_mode_binding}
\end{figure}

To characterise the behavior of the internal modes near the continuum threshold, we introduce the quantity
\beq
    \kappa_{S_n}^{2}=m^{2}-\omega_{S_n}^{2},
    \label{eq:binding_parameter}
\eeq
which measures the separation of the squared bound-state frequencies from the continuum threshold and governs the asymptotic spatial decay of the corresponding modes. Figure~\ref{fig:internal_mode_binding} shows the dependence of $\kappa_{S_n}^{2}/m^{2}$ on the deformation parameter $\epsilon$. As $\epsilon$ increases, the higher internal modes successively approach the continuum threshold. 
The second internal mode becomes increasingly weakly bound, with $\kappa_{S_2}^{2}/m^{2}$ approaching zero. In contrast, the frequency of the first internal mode approaches that of the familiar $\phi^{4}$ shape mode, for which $\kappa_{S_1}^{2}/m^{2}=1/4$.

\newpage
\section{Scattering}\label{Sec:Numerics}

Before presenting the scattering probabilities, we summarize the numerical methods used to evaluate the transition amplitudes. The linearized fluctuation equation is solved on a finite spatial domain $x \in [-L,L]$. The shape-mode frequencies are determined using a shooting and matching procedure with asymptotically decaying boundary conditions, requiring $0 < \omega_{S_n} < m$. The completeness of the bound-state spectrum is checked by counting the nodes of the threshold solutions in each parity sector, following the Sturm oscillation theorem.

The continuum modes are obtained by numerically integrating the Sturm--Liouville equation (\ref{eigen}) using the Numerov method for both even and odd parities. The solutions are matched to their asymptotic plane-wave forms on either side of the kink to extract the coefficients $B_k$, $C_k$, $D_k$, and $E_k$. The even- and odd-parity solutions are normalized separately to unit asymptotic amplitude before constructing the complex continuum modes, in accordance with the normalization convention of Eq.~(\ref{normal}).

The required three-point vertices of Eq.~(\ref{vertex}) are evaluated using Simpson's quadrature, supplemented by analytical contributions from the exterior regions beyond the numerical domain. The continuum modes and interaction integrals are evaluated on a uniform spatial grid with $L=80.0$ and 
$N_x=64001$, corresponding to a grid spacing of $h=0.0025$. 


\subsection{Stokes Scattering}\label{Sec:Stokes}
We first consider Stokes scattering,
\begin{equation}
K_0 + M(k_0)
\longrightarrow
K_{S_n}+M(k_2),
\label{eq:stokes-process}
\end{equation}
where $K_0$ denotes the kink in its ground state, $K_{S_n}$ denotes the kink with the internal shape mode $S_n$ excited, and $M(k)$ denotes a meson of momentum $k$. The label $n$ enumerates the positive-frequency internal modes of the kink. For the present model, the number of such modes increases as $\epsilon\to 0^{+}$.

At leading order in the semiclassical expansion, energy conservation for the Stokes process gives $\omega_{k_0}=\omega_{S_n}+\omega_{k_2}$. Using
$\omega_k=\sqrt{m^2+k^2},$ the magnitude of the outgoing meson momentum is
\begin{equation}
q_{S_n}(k_0)=\sqrt{\left(\omega_{k_0}-\omega_{S_n}\right)^2-m^2}.
\label{eq:q-stokes-n}
\end{equation}
We consider an incident meson approaching the kink from the left with $k_0 > 0$. Since energy conservation fixes only the magnitude of the outgoing  momentum, the outgoing meson can propagate either forward or backward, with asymptotic momenta
\beq
k_2 = \pm q_{S_n}(k_0).
\eeq
Both propagation directions must therefore be included in the total Stokes scattering probability.


The process is kinematically allowed above the threshold
\beq
\omega_{k_0} > \omega_{S_n} + m \quad
\Longleftrightarrow \quad
k_0 > \sqrt{\left(\omega_{S_n} + m\right)^2 - m^2}.
\label{eq:stokes-threshold}
\eeq
Below this threshold, the outgoing momentum in Eq.~\eqref{eq:q-stokes-n} is imaginary and the corresponding Stokes channel is closed. Since the threshold momentum increases with $\omega_{S_n}$, excitation of higher-frequency internal modes requires larger incident meson momenta.

For a meson incident from the left, the effective
three-point vertex introduced in Ref.~\cite{Evslin7}
takes the form
\bea
\widetilde V_{S_n}^{\pm}(k_0) 
&\equiv&
\widetilde V_{S_n,\pm q_{S_n},-k_0}^{(\epsilon)} \nonumber\\
&=&
B_{k_0}V_{S_n,\pm q_{S_n},-k_0}^{(\epsilon)} + C_{k_0}^{*}V_{S_n,\pm q_{S_n},k_0}^{(\epsilon)}.
\label{eq:stokes-effective-vertex}
\eea
The superscript $(\epsilon)$ indicates the dependence of the vertex on the deformation parameter of the
potential. The coefficients $B_k$, $C_k$, $D_k$ and $E_k$ are defined by the asymptotic decomposition of the continuum eigenfunctions,
\beq
\mathfrak g_k(x) =
\begin{cases}
B_ke^{-ikx}+C_ke^{ikx},
& x\to-\infty,\\[2pt]
D_ke^{-ikx}+E_ke^{ikx},
& x\to+\infty,
\end{cases}
\label{eq:continuum-asymptotic}
\eeq
where $k>0$. We choose the continuum modes to satisfy
$\mathfrak g_{-k}(x)=\mathfrak g_k^{*}(x)$ and the
orthonormality condition in Eq.~\eqref{normal}. Together with flux conservation, these conditions imply 
\beq
|B_k|^2 + |C_k|^2 = |D_k|^2 + |E_k|^2 = 1,
\label{cond1}
\eeq
and,
\beq
B_kC_k + D_kE_k = 0.
\label{cond2}
\eeq

The combination $\chi_k^L(x)=C_k^{*}\mathfrak g_k(x)
+B_k\mathfrak g_{-k}(x)$ then represents a physical scattering state with a unit-amplitude incident wave from the left and no incident wave from the right. Equation \eqref{eq:stokes-effective-vertex} is obtained by inserting this scattering state into the cubic interaction vertex.

For a reflective kink, the continuum labels $\pm q_{S_n}$ do not, in general, coincide with the physical propagation directions of the outgoing meson. Each continuum eigenfunction contains both left-moving and right-moving components. Consequently, the physical forward and backward amplitudes are obtained by projecting the outgoing state onto its asymptotic plane-wave components. Writing $q=q_{S_n}(k_0)$, we obtain
\bea
\mathcal A_{S_n}^{F}(k_0)
&=&
D_q^{*}\widetilde V_{S_n}^{+}(k_0)
+
E_q\widetilde V_{S_n}^{-}(k_0), \nonumber\\[4pt]
\mathcal A_{S_n}^{B}(k_0)
&=&
C_q^{*}\widetilde V_{S_n}^{+}(k_0)
+
B_q\widetilde V_{S_n}^{-}(k_0).
\label{eq:stokes-outgoing-projection}
\eea
Here, the coefficients $B_q$, $C_q$, $D_q$ and $E_q$
are evaluated at the outgoing momentum, whereas the coefficients entering Eq.~\eqref{eq:stokes-effective-vertex} are evaluated at the incident momentum.

The physical forward and backward probabilities are
proportional to $|\mathcal A_{S_n}^{F}|^2$ and
$|\mathcal A_{S_n}^{B}|^2$, respectively. The total leading-order Stokes probability is therefore
\bea
P_{S_n}(k_0)
&=&
P_{S_n}^{F}(k_0)+P_{S_n}^{B}(k_0) \nonumber\\[4pt]
&=&
\frac{\lambda}{8\omega_{S_n}k_0q_{S_n}}
\left[
\left|\mathcal A_{S_n}^{F}(k_0)\right|^2
+
\left|\mathcal A_{S_n}^{B}(k_0)\right|^2
\right] \nonumber\\[4pt]
&=&
\frac{\lambda}{8\omega_{S_n}k_0q_{S_n}}
\left[
\left|\widetilde V_{S_n}^{+}(k_0)\right|^2
+
\left|\widetilde V_{S_n}^{-}(k_0)\right|^2
\right].
\label{eq:stokes-total-sum}
\eea
The last equality follows from the unitarity of the
transformation between the orthonormal continuum basis and the physical outgoing channels. Thus, the total probability retains the form derived in
Ref.~\cite{Evslin7}, although its decomposition into
physical forward and backward contributions requires
Eq.~\eqref{eq:stokes-outgoing-projection} for a
reflective kink.

The bare three-point coupling entering Eq.~\eqref{eq:stokes-effective-vertex} is defined, consistently with Eq.~\eqref{vertex}, by
\beq
V_{S_n,k_1,k_2}^{(\epsilon)} = \int_{-\infty}^{+\infty}dx V^{(3)}\left(\sqrt{\lambda}f_\epsilon(x)\right) \mathfrak g_{S_n}(x) \mathfrak g_{k_1}(x) \mathfrak g_{k_2}(x).
\label{eq:three-point-coupling}
\eeq
In the reflectionless limit, choosing the conventional travelling-wave basis with $C_k=E_k=0$, the effective vertex reduces to its reflectionless expression and the physical outgoing amplitudes coincide, up to phase factors, with the corresponding continuum-labelled vertices. The forward and backward probabilities then reduce to those obtained in Ref.~\cite{Evslin7}.

\subsubsection{The large $\epsilon$ limit and comparison with the $\phi^{4}$ kink} \label{sec:large-epsilon-limit}
%

\begin{figure}[htbp]
    \centering

    \begin{subfigure}{1.0\textwidth}
        \centering
        \includegraphics[width=\linewidth]{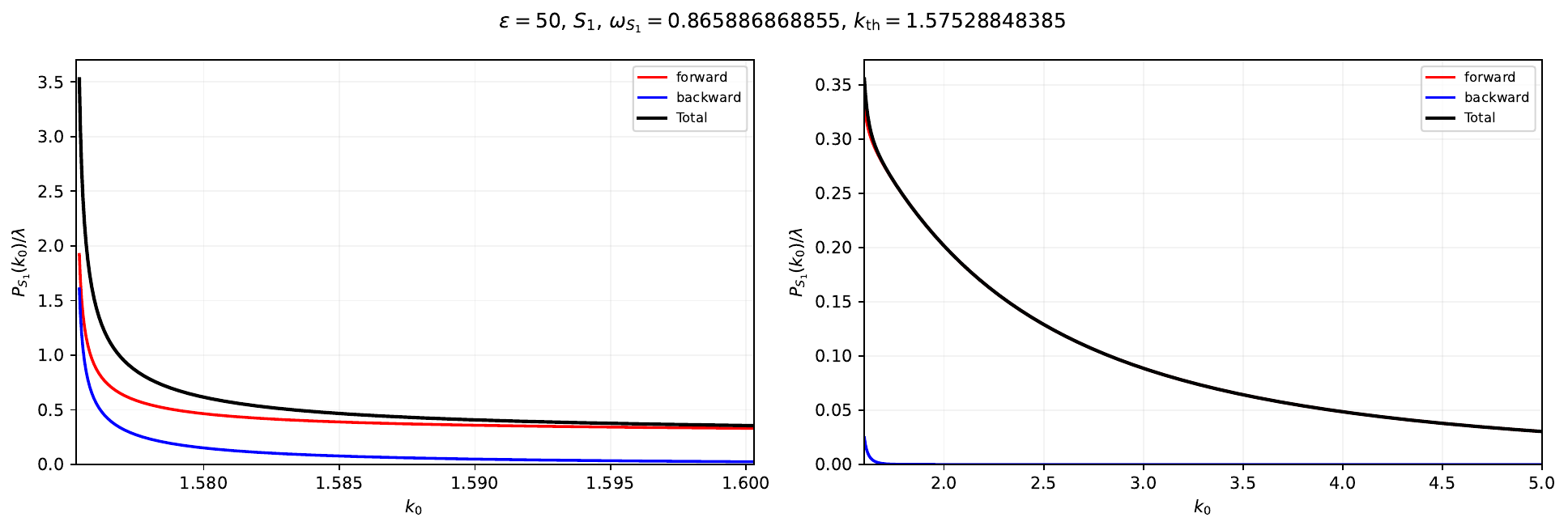}
        \caption{$S_1$}
        \label{fig:stokes-eps50-S1}
    \end{subfigure}

    \vspace{0.3cm}

    \begin{subfigure}{1.0\textwidth}
        \centering
        \includegraphics[width=\linewidth]{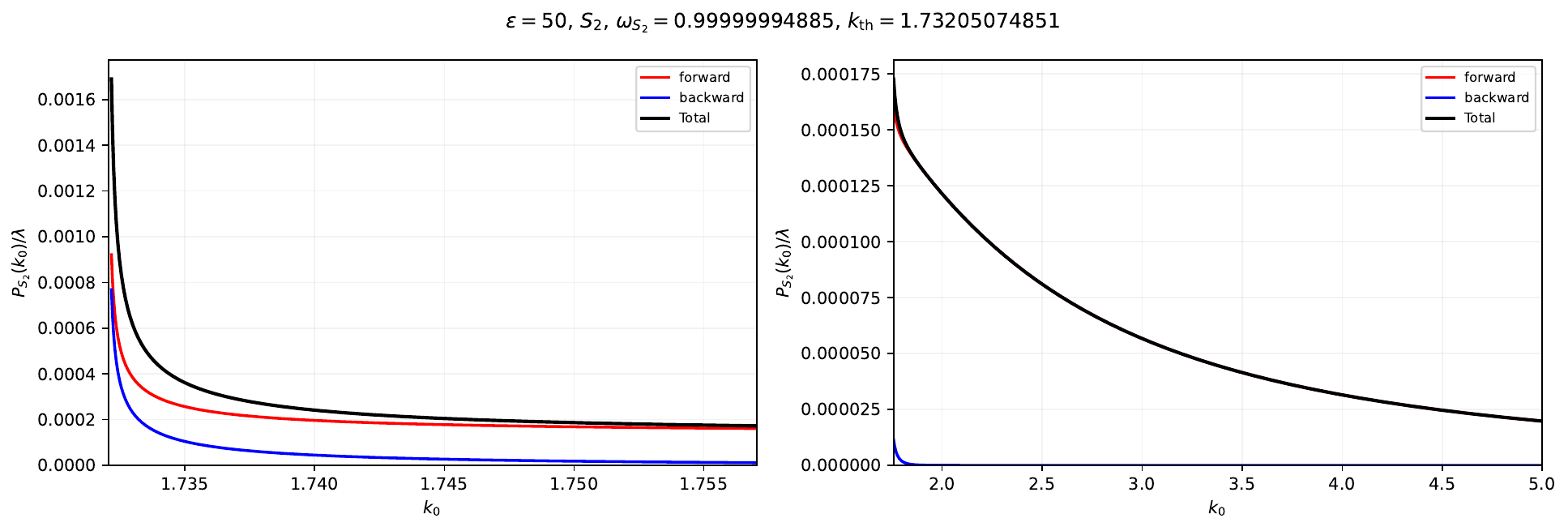}
        \caption{$S_2$}
        \label{fig:stokes-eps50-S2}
    \end{subfigure}

    \caption{Stokes scattering probabilities $P_{S_n}(k_0)/\lambda$ for the two internal modes on the parametric $\phi^{6}$ kink at $\epsilon=50$.
    The upper and lower rows correspond to the internal modes $S_1$ and $S_2$, respectively. All results are presented in units where $m=1$. The upper row, corresponding to $S_1$, approaches the $\phi^{4}$ double-well limit. The curves produced are halved Fig.~1 of Ref.~\cite{Evslin7}.}
    \label{fig:stokes-eps50}
\end{figure}

As $\epsilon\to\infty$, the parametric $\phi^{6}$ potential approaches the double-well $\phi^{4}$ potential, and the corresponding kink approaches the reflectionless $\phi^{4}$ kink. In the conventional travelling-wave basis, the asymptotic coefficients satisfy $C_k,E_k\to0$ for fixed nonzero $k$. The effective interaction vertices therefore reduce to their reflectionless expressions, and the physical forward and backward amplitudes coincide, up to phase factors, with the corresponding continuum-labelled vertices.

To verify that our formalism reproduces the known $\phi^{4}$ result in this limit, we evaluate the Stokes scattering probability associated with the first internal mode $S_1$
at $\epsilon=50$. Although the fluctuation operator still supports two positive-frequency internal modes at this finite value of $\epsilon$, the second is a shallow even bound state whose frequency approaches the continuum threshold as $\epsilon\to\infty$.

The numerically obtained frequency of the first internal mode is $\omega_{S_1}\simeq0.86589m$, in close agreement with the analytical $\phi^{4}$ result $\omega_{S_1}=\frac{\sqrt{3}}{2}m\simeq0.86603m$.
The corresponding Stokes threshold is
\beq
k_0^{\rm thr} = \sqrt{\left(m + \omega_{S_1}\right)^2 - m^2} \simeq1.57529m,
\label{eq:Kthr}
\eeq
which approaches the analytical $\phi^{4}$ threshold $k_{0}^{\rm thr}\simeq1.57545m$ obtained in Ref.~\cite{Evslin7}.



The numerical results are shown in Fig.~\ref{fig:stokes-eps50}. In the left panel we plot $P_{S_1}(k_0)/\lambda$ in the immediate
vicinity of the threshold. Note that to compare with the $\phi^4$ results of Ref.~\cite{Evslin7}, one might use the conversion $\lambda' = \lambda/2$, which accounts for the different normalizations of the potential in the two models. Consequently, our normalized scattering probabilities $P_{S_1}/\lambda$ approach one-half of the corresponding probabilities $P_S/\lambda'$ reported in Ref.~\cite{Evslin7} in the large
$\epsilon$ limit, at fixed incident momentum above threshold. All three curves, forward (red), backward (blue) and total (black), exhibit a pronounced enhancement as the threshold is approached over the investigated momentum range, consistent with the inverse-momentum phase-space enhancement of the reflectionless $\phi^4$ limit in $(1+1)$ dimensions.
As $k_0$ increases above threshold, the backward contribution falls off
rapidly while the forward contribution remains sizable, so that
the total probability becomes forward-dominated. The right panel
shows the same quantities on a wider momentum range,
which are also in agreement with the behavior found for the
$\phi^{4}$ kink in Ref.~\cite{Evslin7}. The quantitative agreement between our $\epsilon=50$ curves and Fig.~1 of Ref.~\cite{Evslin7} gives us confidence that the results presented for finite $\epsilon$ correctly capture the physics of Stokes scattering on the parametric $\phi^{6}$ kink.

\subsubsection{The small $\epsilon$ limit} \label{sec:small-epsilon-limit}

\begin{figure}[htbp]
    \centering

    \begin{subfigure}{1.0\textwidth}
        \centering
        \includegraphics[width=\linewidth]{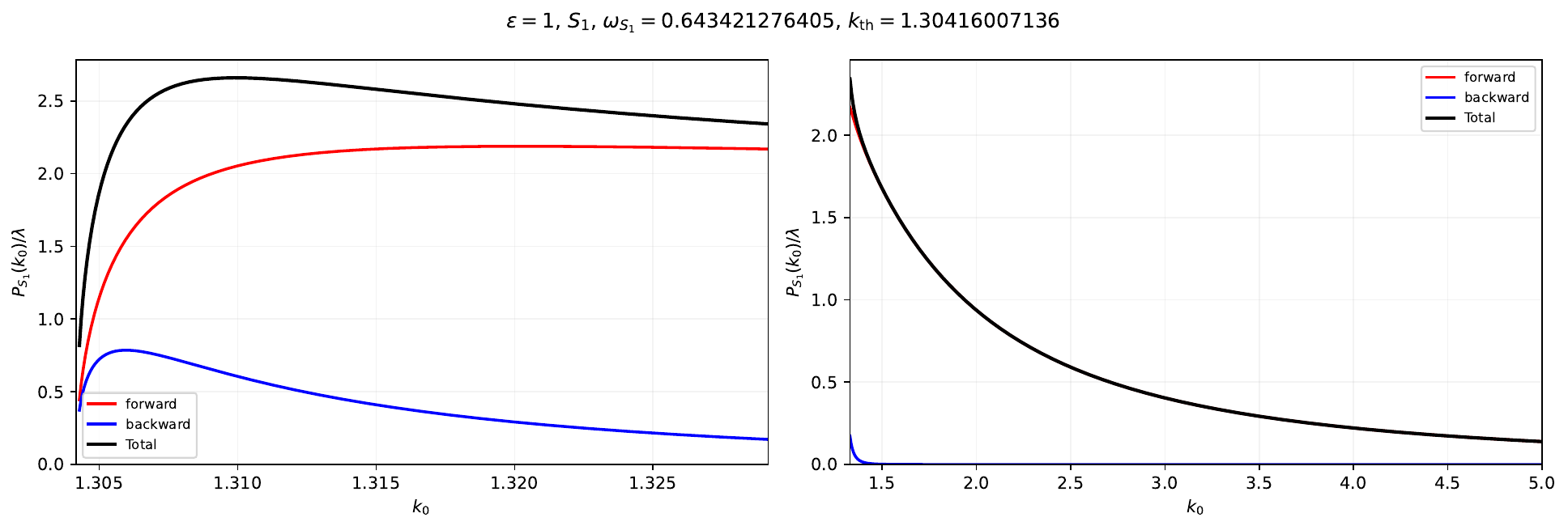}
        \caption{$S_1$}
        \label{fig:stokes-eps1-S1}
    \end{subfigure}

    \vspace{0.3cm}

    \begin{subfigure}{1.0\textwidth}
        \centering
        \includegraphics[width=\linewidth]{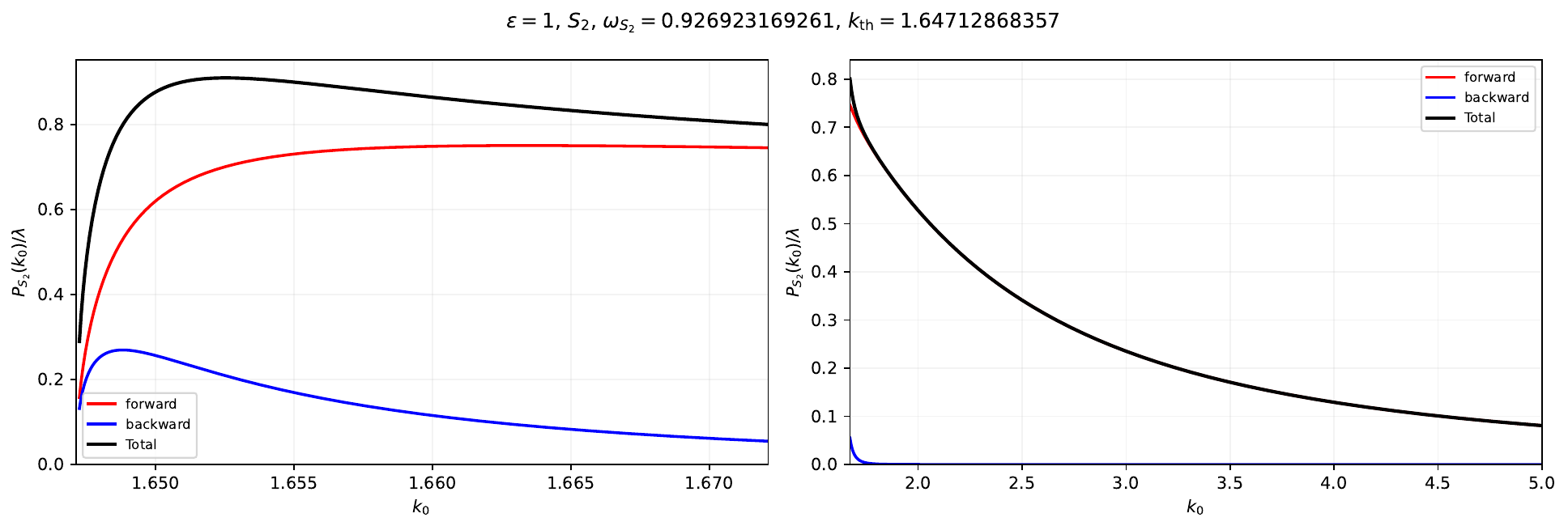}
        \caption{$S_2$}
        \label{fig:stokes-eps1-S2}
    \end{subfigure}

    \caption{Stokes scattering probabilities $P_{S_n}(k_0)/\lambda$ for $\epsilon=1$, where two shape modes are present.
    The upper and lower rows correspond to the internal modes $S_1$ and $S_2$, respectively.
    All results are presented in units where $m=1$.}
    \label{fig:stokes-eps1}
\end{figure}

\begin{figure}[htbp]
    \centering

    \begin{minipage}{0.49\textwidth}
        \centering
        \includegraphics[width=\linewidth]{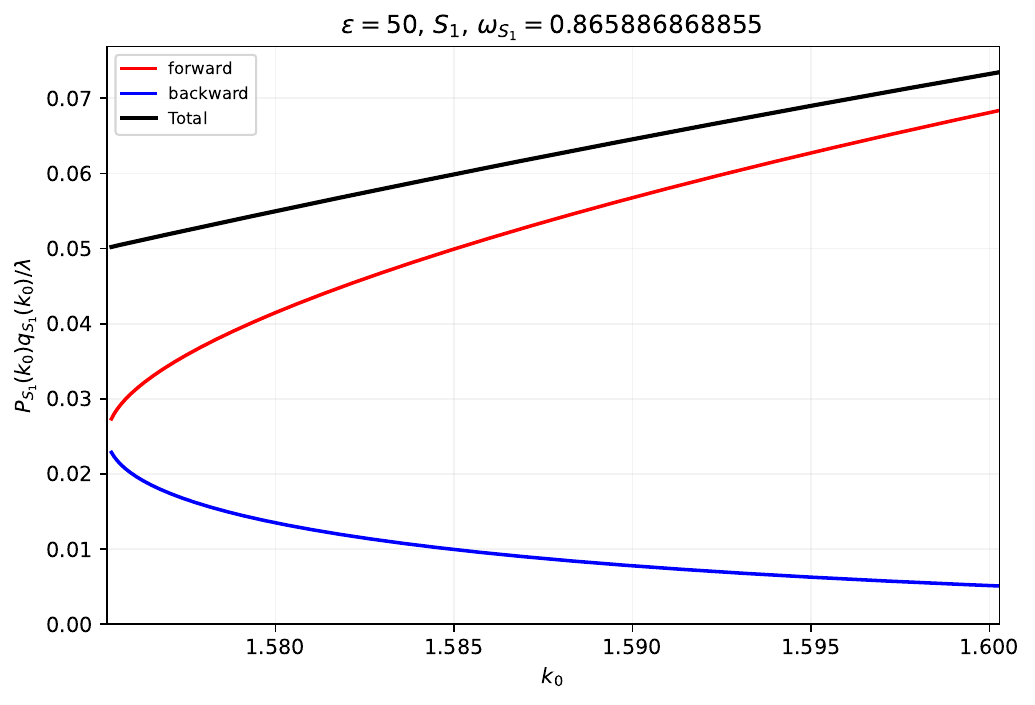}
        \par\smallskip
        \textnormal{(a)}
    \end{minipage}
    \hfill
    \begin{minipage}{0.49\textwidth}
        \centering
        \includegraphics[width=\linewidth]{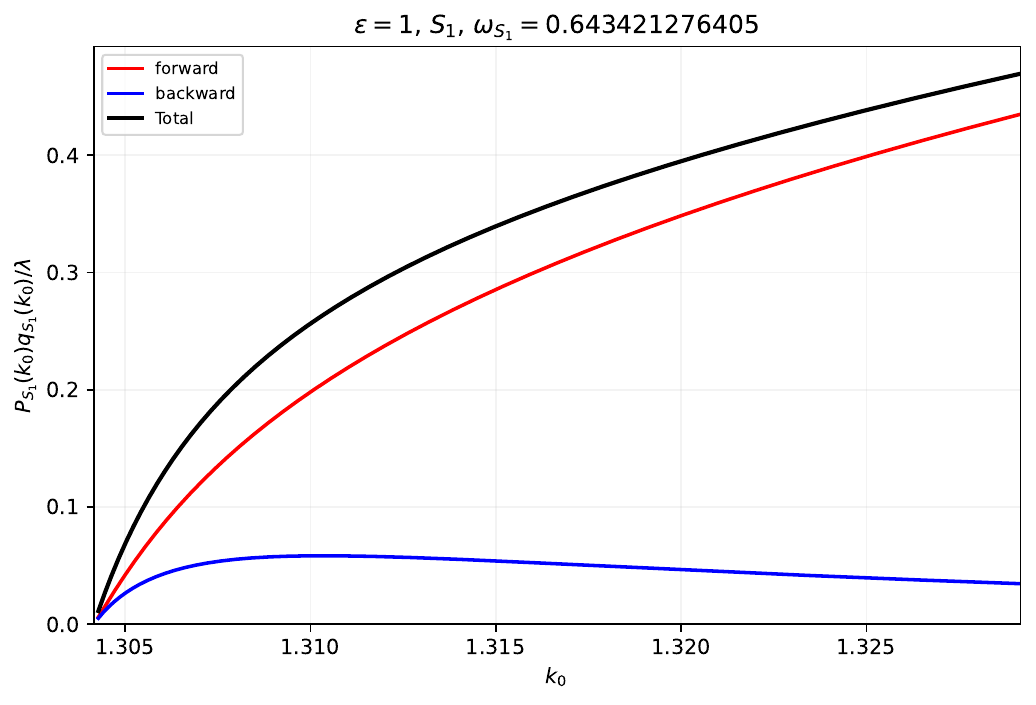}
        \par\smallskip
        \textnormal{(b)}
    \end{minipage}

    \caption{Momentum-weighted Stokes scattering
    probabilities $P_{S_1}(k_0)q_{S_1}(k_0)/\lambda$
    near the threshold for (a) $\epsilon=50$ and
    (b) $\epsilon=1$.}
    \label{fig:stokes-threshold-product}
\end{figure}

The numerical results for $\epsilon=1$, where the kink supports two internal modes, are shown in Fig.~\ref{fig:stokes-eps1}. The upper and lower rows
correspond respectively to the first shape mode $S_1$ and the
second shape mode $S_2$, whose frequencies are $\omega_{S_1}\simeq 0.643m $ and $\omega_{S_2}\simeq 0.927m$. Each mode is excited through a
distinct Stokes channel, and hence each has its own kinematical
threshold $ k_0^{\rm thr}\big|_{S_1}\simeq 1.304$ and
$k_0^{\rm thr}\big|_{S_2}\simeq 1.647m.$ Below its threshold, the corresponding Stokes probability
vanishes identically, since the outgoing meson momentum $q_{S_n}(k_0)$ would be imaginary. 
Above the threshold, the Stokes scattering probability at $\epsilon=1$ exhibits a finite maximum, as shown in Fig.~\ref{fig:stokes-eps1}, in contrast to the pronounced near-threshold enhancement observed at large $\epsilon$. To understand this qualitative difference, we recall from Eq.~\eqref{eq:stokes-total-sum} that the leading-order Stokes scattering probability contains the phase-space factor $1/q_{S_n}$. The resulting threshold behavior, however, also depends on the momentum dependence of the effective three-point vertices. To isolate their contribution, we consider the product 
$P_{S_1}(k_0)q_{S_1}(k_0)/\lambda$, shown in Fig.~\ref{fig:stokes-threshold-product}.

For $\epsilon=50$, this product remains non-zero over the investigated near-threshold momentum range, exhibiting behavior consistent with that of the reflectionless $\phi^4$ limit. In contrast, for $\epsilon=1$, the product decreases towards zero as the threshold is approached, indicating a suppression of the corresponding scattering amplitudes.

The origin of this suppression can be understood from the low-momentum behavior of the continuum eigenfunctions. The parametric CL and $\phi^4$ kinks possess the same parity structure, which determines the allowed contributions to the three-point vertices but does not by itself determine their threshold behavior. In particular, since both the cubic interaction and the first internal mode $S_1$ are odd under 
spatial reflection, the corresponding three-point vertex receives contributions from continuum modes of equal parity. For an even internal mode, such as $S_2$, the allowed contributions instead involve continuum modes of opposite parity.

To examine the threshold behavior, we write $q=q_{S_n}$ and consider a regular, unnormalized continuum solution $u_q(x)$ with fixed initial normalization. Its asymptotic form on the positive half-line is
\beq
    u_q(x)\sim a_\epsilon(q)\cos(qx)
    +\frac{b_\epsilon(q)}{q}\sin(qx).
    \label{uq(x)}
\eeq
At the continuum threshold, this reduces to
\beq
    u_0(x)\sim a_\epsilon(0)+b_\epsilon(0)x.
\eeq
Normalizing the asymptotic oscillation amplitude to unity gives
\beq
    g_q(x)=
    \frac{q\,u_q(x)}
    {\sqrt{q^2a_\epsilon^2(q)+b_\epsilon^2(q)}}.
\eeq
For a nonresonant threshold, $b_\epsilon(0)\neq0$, and hence the normalized continuum eigenfunction behaves at fixed $x$ as
\beq
    g_q(x)\sim
    \frac{q}{|b_\epsilon(0)|}u_0(x),
    \qquad q\to 0^+.
    \label{newq}
\eeq
In the absence of a threshold resonance in either parity sector, both continuum components therefore vanish linearly with the outgoing momentum within the interaction region. Since the outgoing continuum eigenfunction enters the three-point vertex in Eq.~\eqref{eq:three-point-coupling} linearly, the effective 
vertices defined in Eq.~\eqref{eq:stokes-effective-vertex} satisfy
\beq
    \widetilde{V}_{S_n}^{\pm}(k_0)
    =\mathcal{O}(q_{S_n}).
\eeq
It then follows from Eq.~\eqref{eq:stokes-total-sum} that
\beq
    P_{S_n}(k_0)=\mathcal{O}(q_{S_n}),
    \qquad q_{S_n}\to0^+.
\eeq
Thus, the dynamical suppression of the effective vertices overcomes the inverse-momentum phase-space enhancement, and the Stokes scattering probability vanishes at the threshold.

\begin{figure}
    \centering
    \includegraphics[width=\linewidth]{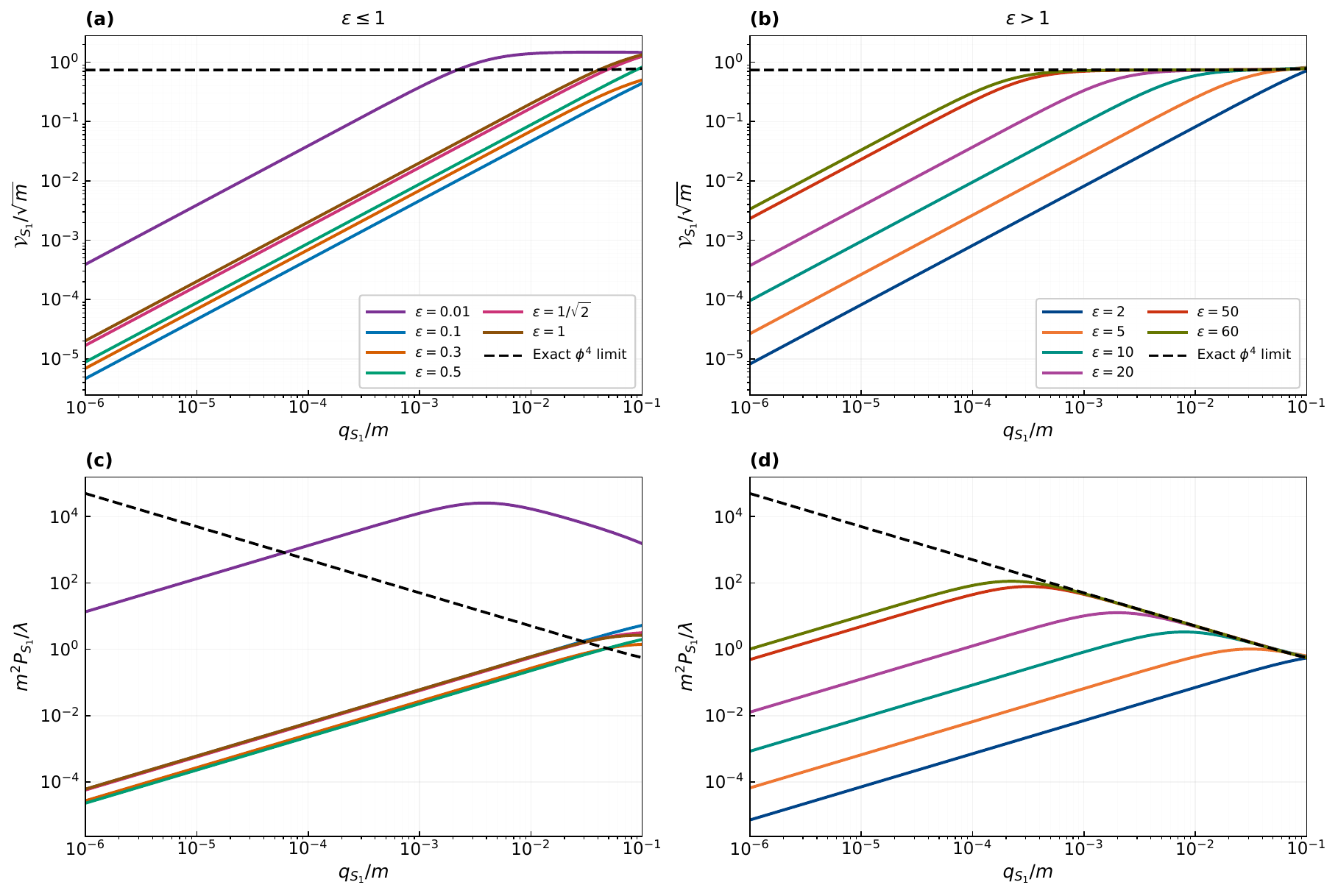}
    \caption{Threshold behavior of the combined effective three-point vertex $\mathcal{V}_{S_1}/\sqrt{m}$ in panels (a) and (b), and the total Stokes scattering probability $m^2P_{S_1}/\lambda$ in panels (c) and (d), as functions of the outgoing meson momentum $q_{S_1}/m$. The left and right panels correspond to $\epsilon\leq1$ and $\epsilon>1$, respectively. The black dashed curves represent the exact reflectionless $\phi^4$ limit. For the investigated finite deformation parameters, both the effective vertex magnitude and the Stokes scattering probability vanish linearly at sufficiently small outgoing momenta. The narrowing of the linear suppression region at large $\epsilon$ illustrates the non-uniform approach to the $\phi^4$ limit.}
    \label{fig:threshold_grouped}
\end{figure}

To examine this threshold behavior numerically, we introduce the combined effective three-point vertex magnitude
\beq
    \mathcal{V}_{S_1}(q,\epsilon)
    =
    \sqrt{
        \left|\widetilde{V}_{S_1}^{+}(k_0)\right|^2
        +
        \left|\widetilde{V}_{S_1}^{-}(k_0)\right|^2
    },
    \label{eq:combined_effective_vertex}
\eeq
where $k_0$ is determined by energy conservation for a given outgoing momentum $q=q_{S_1}$. Figure~\ref{fig:threshold_grouped} shows the dependence of $\mathcal{V}_{S_1}/\sqrt{m}$ and $m^2P_{S_1}/\lambda$ on the outgoing meson momentum for the deformation parameters considered in Table~\ref{phi6_internal_modes}, together with the corresponding results in the exact $\phi^4$ limit.

For all investigated finite values of $\epsilon$, the numerical results are consistent with the linear momentum dependence derived above. At large deformation, the slope of the effective vertex increases while the momentum range over which the linear suppression occurs becomes progressively narrower. In contrast, the effective vertex in the exact $\phi^4$ limit approaches a non-zero threshold value, giving rise to the inverse-momentum enhancement of the corresponding Stokes scattering probability.

The fluctuation operator of the exact $\phi^4$ kink, however, possesses an even threshold resonance,
\beq
    u_*(x)=\frac{1}{2}
    \left[3\tanh^2\left(\frac{mx}{2}\right)-1\right],
\eeq
which satisfies $u_*(\pm\infty)=1$. At large but finite deformation, this resonance becomes a shallow even bound state, as discussed in Ref.~\cite{Mulyanto} and illustrated by the behavior of $\kappa_{S_2}$ in 
Fig.~\ref{fig:internal_mode_binding}. Its binding momentum satisfies
\beq
    \frac{\kappa_{S_2}}{m}
    =\frac{4}{5\epsilon^2}
    +\mathcal{O}(\epsilon^{-4}).
    \label{newq1}
\eeq

The connection between the shallow bound state and the threshold slope follows by analytically continuing the even-parity continuum solution in Eq.~(\ref{uq(x)}) to $q=i\kappa_{S_2}$. The absence of an exponentially growing component requires
\beq
    b_\epsilon(i\kappa_{S_2})
    =-\kappa_{S_2}a_\epsilon(i\kappa_{S_2}).
\eeq
In the shallow-binding limit, this implies $b_\epsilon(0)\sim-\kappa_{S_2}a_\epsilon(0)$. Defining the threshold slope
\beq
    C_{S_1}(\epsilon)
    =
    \underset{q_{S_1}\to 0^+}{\mathrm{lim}}
    \frac{\mathcal{V}_{S_1}(q_{S_1},\epsilon)}
    {q_{S_1}},
\eeq
we obtain, using Eqs.~\eqref{newq} and \eqref{newq1},
\beq
    C_{S_1}(\epsilon)
    \sim
    \frac{\mathcal{V}_{S_1}^{\phi^4}(0)}
    {\kappa_{S_2}}
    \sim
    \frac{5\mathcal{V}_{S_1}^{\phi^4}(0)}{4m}
    \epsilon^2,
\eeq
where $\mathcal{V}_{S_1}^{\phi^4}(0)$ denotes the nonzero threshold vertex magnitude of the exact $\phi^4$ model. Thus, at large deformation, the slope grows quadratically with $\epsilon$, while the momentum interval $q_{S_1}\ll\kappa_{S_2}$ over which the linear approximation is valid shrinks towards zero.

In the exact $\phi^4$ limit, $b_\infty(0)=0$, and the normalized even continuum eigenfunction approaches a 
non-vanishing threshold solution. The corresponding effective vertices for $S_1$ consequently acquire a 
non-zero threshold magnitude, consistently with the analytical $\phi^4$ scattering result. The threshold and large-deformation limits therefore do not commute. The inverse-velocity enhancement observed at large but finite $\epsilon$ over the sampled momentum range must thus be distinguished from the strict threshold behavior.

\begin{figure}[htbp]
    \centering

    \begin{subfigure}[b]{0.48\textwidth}
        \centering
        \includegraphics[width=\linewidth]{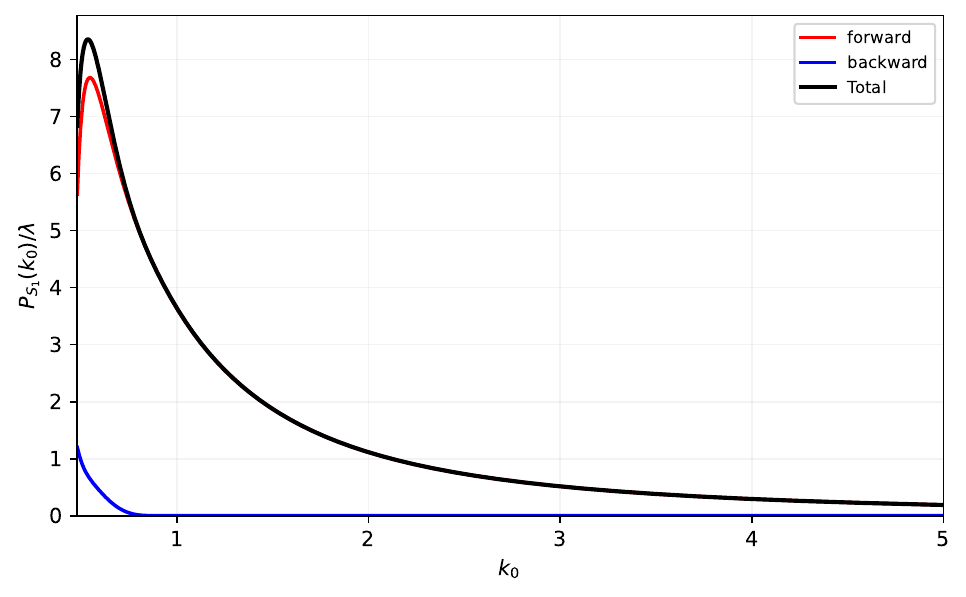}
        \caption{}
        \label{fig:stokes-eps01-S1}
    \end{subfigure}
    \hfill
    \begin{subfigure}[b]{0.48\textwidth}
        \centering
        \includegraphics[width=\linewidth]{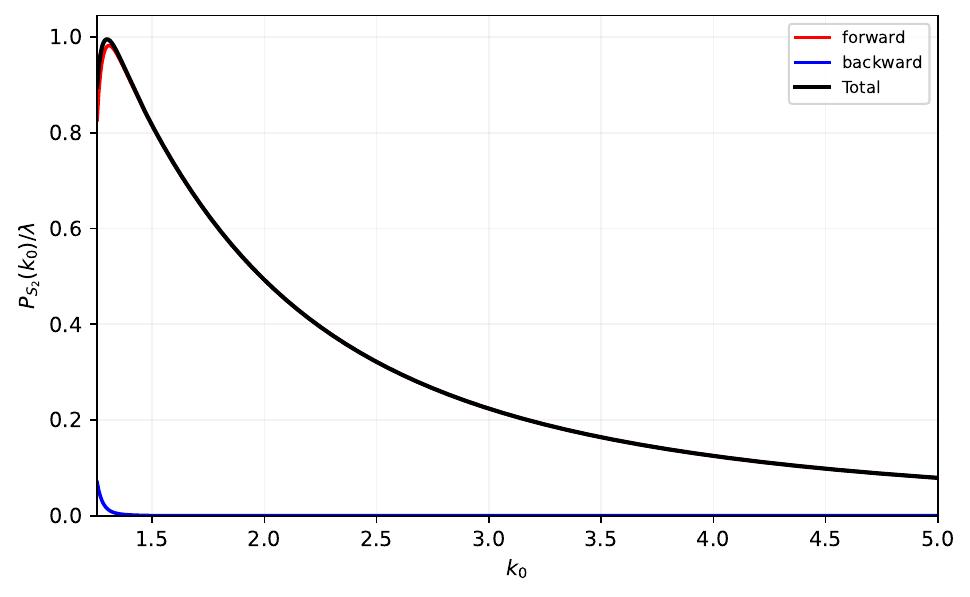}
        \caption{}
        \label{fig:stokes-eps01-S2}
    \end{subfigure}

    \par\vspace{0.3cm}

    \begin{subfigure}[b]{0.48\textwidth}
        \centering
        \includegraphics[width=\linewidth]{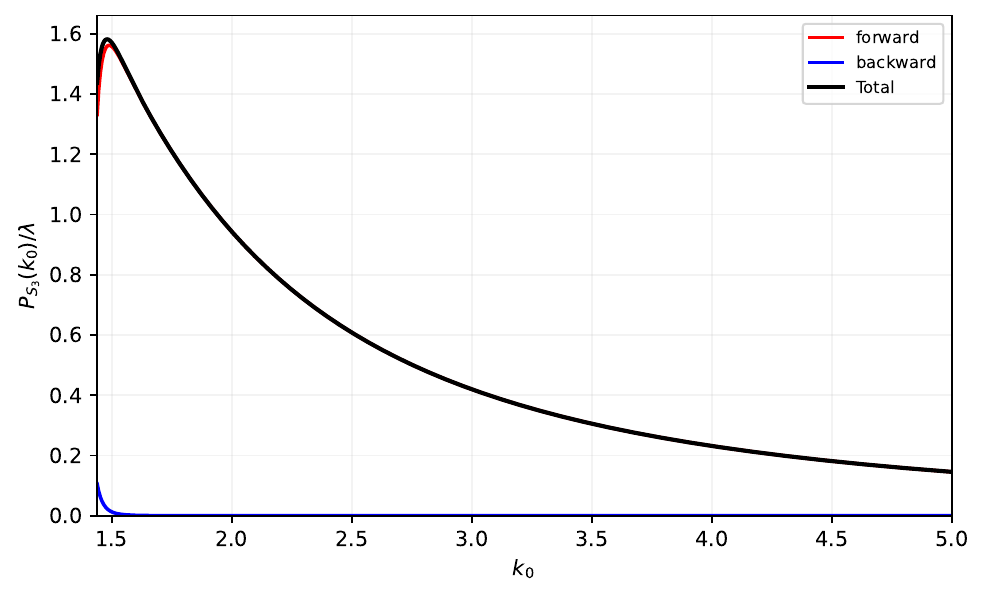}
        \caption{}
        \label{fig:stokes-eps01-S3}
    \end{subfigure}
    \hfill
    \begin{subfigure}[b]{0.48\textwidth}
        \centering
        \includegraphics[width=\linewidth]{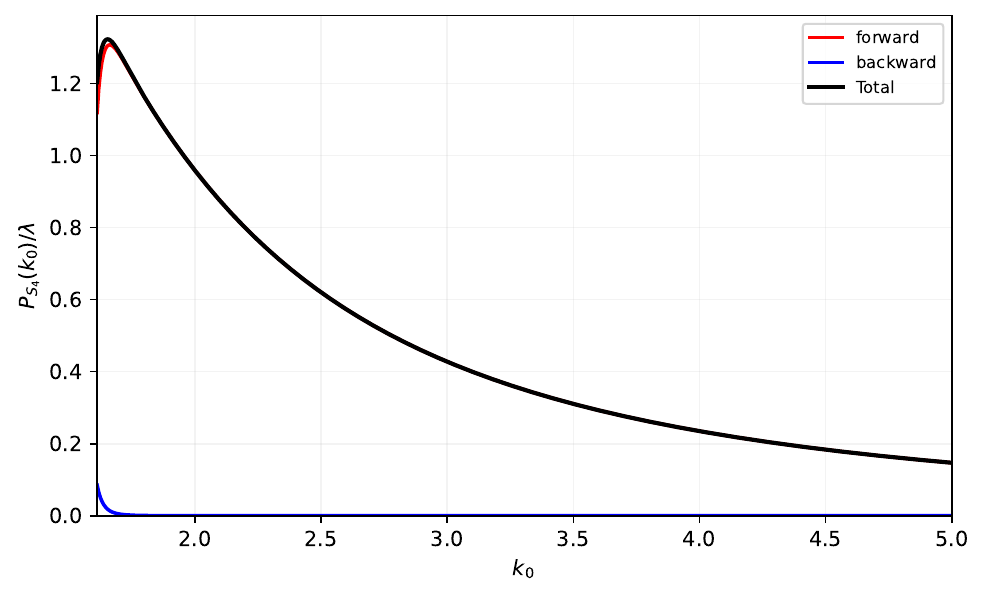}
        \caption{}
        \label{fig:stokes-eps01-S4}
    \end{subfigure}

    \par\vspace{0.3cm}

    \begin{subfigure}[b]{0.48\textwidth}
        \centering
        \includegraphics[width=\linewidth]{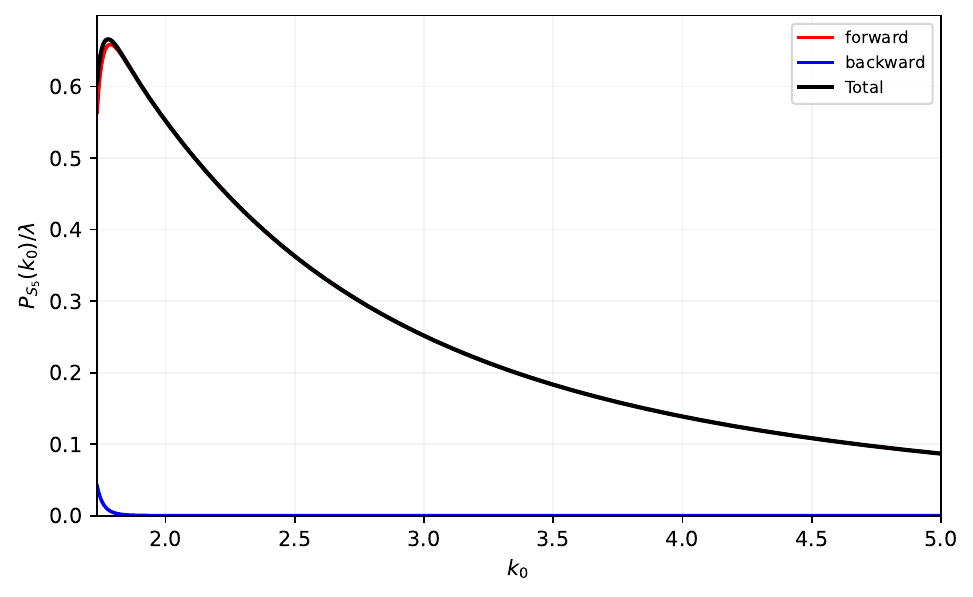}
        \caption{}
        \label{fig:stokes-eps01-S5}
    \end{subfigure}

    \caption{Stokes scattering probabilities
    $P_{S_n}(k_0)/\lambda$ for the five internal modes
    of the CL kink at $\epsilon=0.1$:
    (a) $S_1$, (b) $S_2$, (c) $S_3$, (d) $S_4$,
    and (e) $S_5$.}
    \label{fig:stokes-eps01}
\end{figure}

The Stokes scattering probabilities for $\epsilon=0.1$ are shown in
Fig.~\ref{fig:stokes-eps01}. For this value of the deformation
parameter, the CL kink supports five positive-frequency internal
modes, denoted by $S_1,\ldots,S_5$, with frequencies which are shown in Table \ref{phi6_internal_modes}. The panels (a)--(e) correspond, respectively, to excitation of these five internal modes. Each internal mode defines an independent inelastic Stokes channel and
therefore possesses its own kinematic threshold. The corresponding thresholds are approximately given in the fourth column of Table~\ref{phi6_internal_modes}. It can be seen that for the lowest internal mode $S_1$, the backward contribution is clearly visible close to threshold, indicating a non-negligible effect of the reflective continuum associated with the CL kink. Nevertheless, the forward channel provides the dominant contribution to the total probability. For the higher internal modes $S_2$--$S_5$, the backward contribution is strongly suppressed over most of the momentum range, and consequently the total probability almost
coincides with the forward contribution.

Another important feature of Fig.~\ref{fig:stokes-eps01} is the
successive displacement of the onset of the Stokes channels toward larger incident momenta as the internal-mode frequency increases. This follows
directly from the kinematic threshold condition: exciting a higher-frequency
internal mode requires a larger energy transfer from the incoming meson. The magnitude of the probability, however, does not vary monotonically
with the internal-mode number.  This reflects the fact that the scattering
strength is determined not only by the available phase space but also by
the mode-dependent overlap integral $\widetilde V_{S_n,q_{S_n},-k_0}$, which depends on the parity of each internal mode as well as on the reflective continuum wave functions. Thus, the five panels demonstrate that decreasing
$\epsilon$ opens several distinct inelastic channels with different
thresholds and different transition strengths.

\subsection{Anti-Stokes Scattering}\label{Sec:Anti-stokes}
We next consider anti-Stokes scattering,
\beq
K_{S_n} + M(k_0) \longrightarrow K_0+M(k_2),
\label{eq:Anti-stokes-process}
\eeq
in which the interaction between the incoming meson and the excited kink results in the de-excitation of the internal mode $S_n$. The energy $\omega_{S_n}$ released by the kink is transferred to the meson, so that the outgoing meson carries more energy than the incoming meson.

At leading order in the semiclassical expansion, energy conservation gives $\omega_{k_0} + \omega_{S_n}=\omega_{k_2}$, which implies that the magnitude of the outgoing meson momentum is
\beq
q_{S_n}(k_0) = \sqrt{\left(\omega_{k_0} + \omega_{S_n}\right)^2-m^2}.
\label{eq:q-Anti-stokes-n}
\eeq
As in the Stokes case, both outgoing propagation directions, corresponding to $k_2=\pm q_{S_n}(k_0)$, must be included in the total scattering probability.

Unlike Stokes scattering, anti-Stokes scattering has no positive kinematical threshold for the incoming meson momentum. The process is allowed for any $k_0>0$, since $\omega_{k_0} + \omega_{S_n} > m$ is automatically satisfied for $\omega_{k_0}\geq m$ and $\omega_{S_n}>0$.

In the limit $k_0\to 0^+$, the outgoing momentum approaches the finite value
\beq
\underset{k_0\to 0^+}{\mathrm{lim}} q_{S_n}(k_0) = \sqrt{\omega_{S_n}\left(2m+\omega_{S_n}\right)},
\label{eq:anti-stokes-low-momentum}
\eeq
which coincides with the incoming momentum threshold of the corresponding Stokes process in
Eq.~\eqref{eq:stokes-threshold}.

Following the construction introduced in Sec.~\ref{Sec:Stokes}, the effective three-point vertices associated with the two continuum labels are
\bea
\widetilde V_{S_n}^{\mathrm{as},\pm}(k_0) &\equiv&
\widetilde V_{S_n,\pm q_{S_n},-k_0}^{(\epsilon)} \nonumber\\
&=&
B_{k_0}V_{S_n,\pm q_{S_n},-k_0}^{(\epsilon)} +
C_{k_0}^{*}V_{S_n,\pm q_{S_n},k_0}^{(\epsilon)},
\label{eq:anti-stokes-effective-vertex}
\eea
where the bare three-point vertices are defined in Eq.~\eqref{eq:three-point-coupling}.

Using the outgoing-channel projection introduced in Eq.~\eqref{eq:stokes-outgoing-projection} and writing $q=q_{S_n}(k_0)$, the physical forward and backward
anti-Stokes amplitudes are
\bea
\mathcal A_{S_n}^{\mathrm{as},F}(k_0)
&=&
D_q^{*}\widetilde V_{S_n}^{\mathrm{as},+}(k_0)
+
E_q\widetilde V_{S_n}^{\mathrm{as},-}(k_0), \nonumber\\[4pt]
\mathcal A_{S_n}^{\mathrm{as},B}(k_0)
&=&
C_q^{*}\widetilde V_{S_n}^{\mathrm{as},+}(k_0)
+
B_q\widetilde V_{S_n}^{\mathrm{as},-}(k_0).
\label{eq:anti-stokes-outgoing-projection}
\eea

The total leading-order anti-Stokes probability associated with the internal mode $S_n$ is therefore
\bea
P_{S_n}^{\mathrm{as}}(k_0)
&=&
P_{S_n}^{\mathrm{as},F}(k_0) + P_{S_n}^{\mathrm{as},B}(k_0) \nonumber\\[4pt]
&=&
\frac{\lambda}{8\omega_{S_n}k_0q_{S_n}} \left[\left|\mathcal A_{S_n}^{\mathrm{as},F}(k_0)\right|^2 + \left|\mathcal A_{S_n}^{\mathrm{as},B}(k_0)\right|^2\right] \nonumber\\[4pt]
&=&
\frac{\lambda}{8\omega_{S_n}k_0q_{S_n}} \left[\left|\widetilde V_{S_n}^{\mathrm{as},+}(k_0)\right|^2 + \left|\widetilde V_{S_n}^{\mathrm{as},-}(k_0)\right|^2\right],
\label{eq:anti-stokes-total-sum}
\eea
where the last equality follows from the unitarity of the outgoing-channel transformation, as discussed in Sec.~\ref{Sec:Stokes}.

Since $q_{S_n}$ remains finite and nonzero as $k_0\to 0^+$, the inverse incoming-momentum factor in Eq.~\eqref{eq:anti-stokes-total-sum} can lead to a low-momentum enhancement of the anti-Stokes probability. However, the actual behavior depends on the momentum dependence of the interaction amplitudes. For a reflective kink, their suppression at small incoming momenta may compensate for this kinematical enhancement.

\begin{figure}[htbp]
    \centering

    \begin{minipage}{0.98\textwidth}
        \centering
        \includegraphics[width=\linewidth]{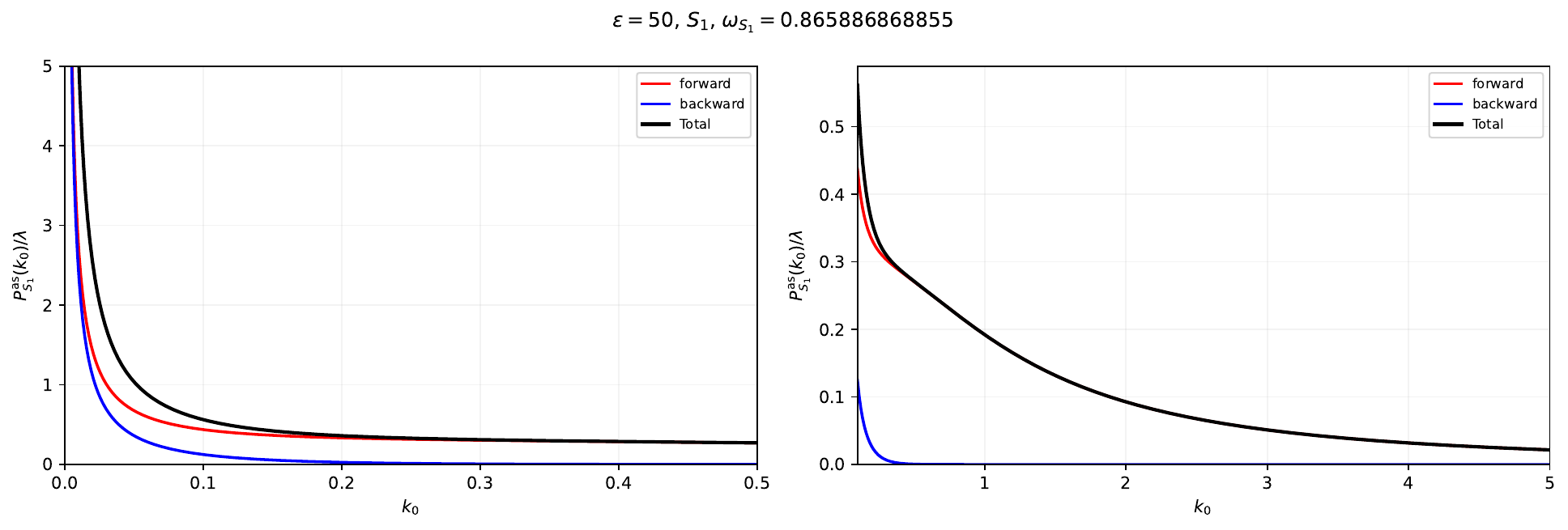}

        \textnormal{(a) $S_1$}
    \end{minipage}

    \vspace{0.5em}

    \begin{minipage}{0.98\textwidth}
        \centering
        \includegraphics[width=\linewidth]{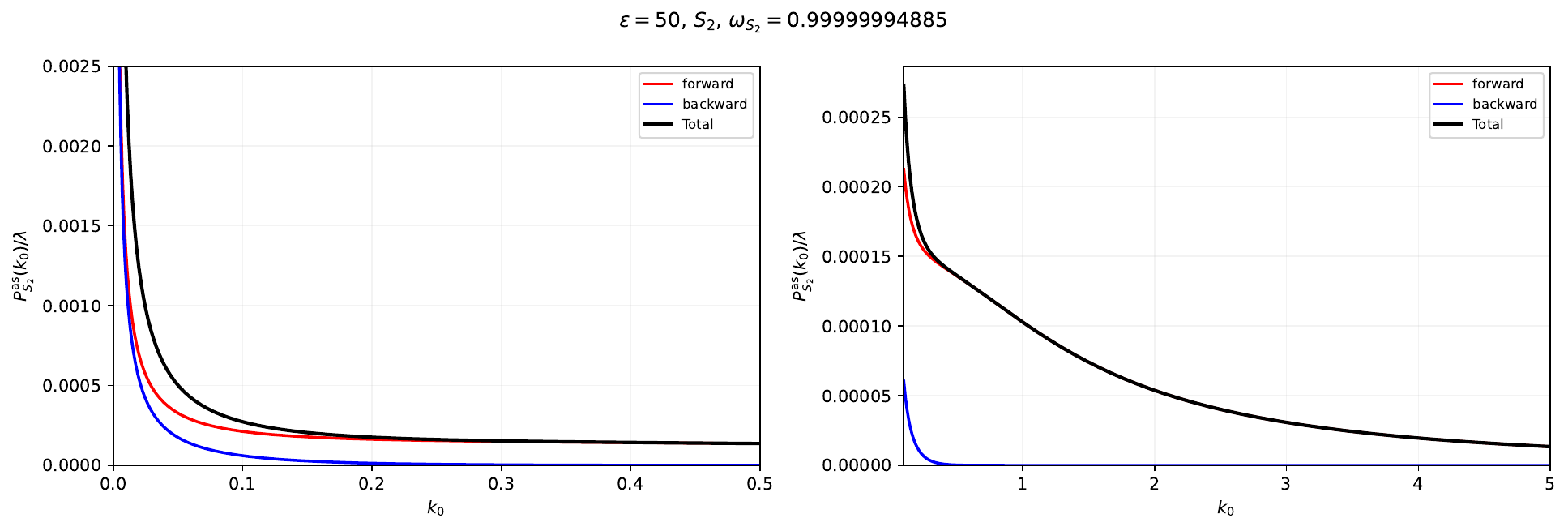}

        \textnormal{(b) $S_2$}
    \end{minipage}

    \caption{
    Anti-Stokes scattering probabilities 
    $P_{S_n}^{\rm as}(k_0)/\lambda$ for the two internal 
    modes of the parametric $\phi^6$ kink at $\epsilon=50$.
    The upper and lower rows correspond to the internal 
    modes $S_1$ and $S_2$, respectively. All results are presented in units 
    where $m=1$. The upper row which contain $S_1$ approaches the $\phi^4$ limit. The behaviors is consistent with the result for the $\phi^4$ kink in Ref.~\cite{Evslin7}}
    \label{fig:anti-stokes-epsilon-50}
\end{figure}

The numerical results for anti-Stokes scattering in the large-$\epsilon$ regime are shown in Fig.~\ref{fig:anti-stokes-epsilon-50} for $\epsilon=50$, where the model reduces to the reflectionless $\phi^4$ kink. Here, for consistency with the $\phi^4$ model and to facilitate a direct comparison, one can again use the parameter conversion $\lambda'=\frac{\lambda}{2}$. The left panel shows the region of small incoming momentum, while the right panel shows a wider range up to $k_0 = 5.0$. As expected, the total probability (black curve) grows as $k_0 \to 0$. This low-momentum enhancement is a generic feature of anti-Stokes scattering and originates from the behavior of the vertex at small momentum. At large $k_0$, the probability falls off monotonically. The forward contribution (red curve) dominates at all momenta, while the backward contribution (blue curve) is strongly suppressed and becomes negligible for $k_0 \gtrsim 0.5$. These curves reproduce the qualitative features of the $\phi^4$ anti-Stokes scattering results in Ref. \cite{Evslin7}.

\begin{figure}[htbp]
    \centering

    \begin{subfigure}{1.0\textwidth}
        \centering
        \includegraphics[width=\linewidth]{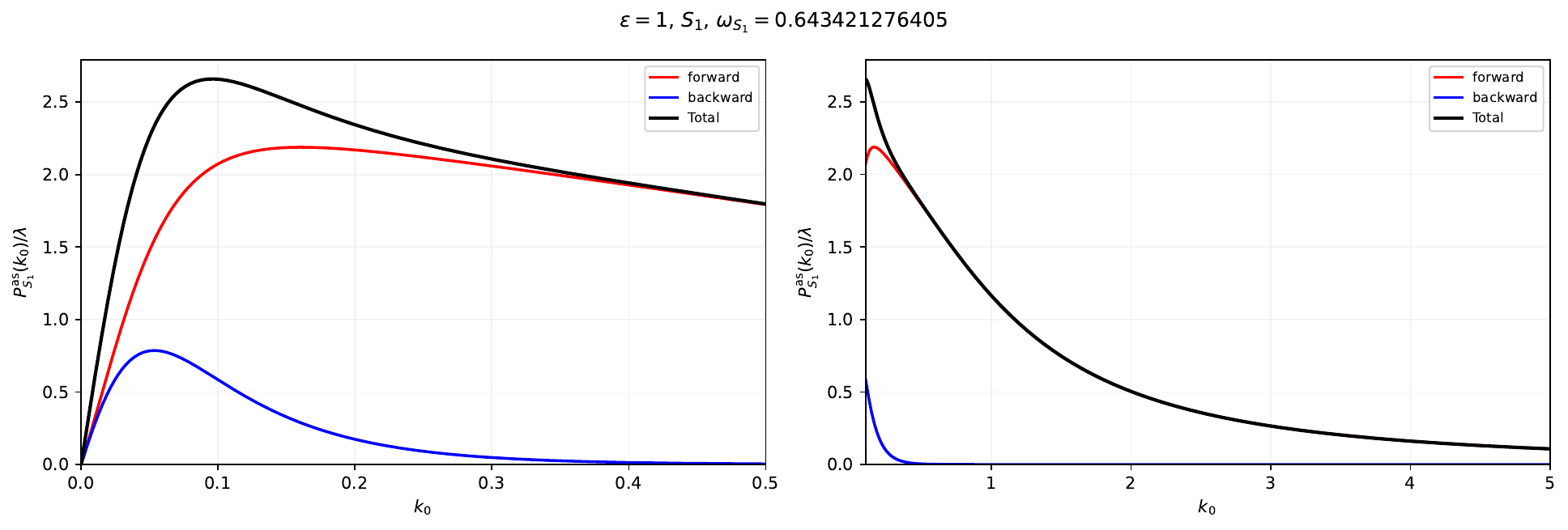}
        \caption{$S_1$}
        \label{fig:antistokes-eps1-S1}
    \end{subfigure}

    \par\vspace{0.3cm}

    \begin{subfigure}{1.0\textwidth}
        \centering
        \includegraphics[width=\linewidth]{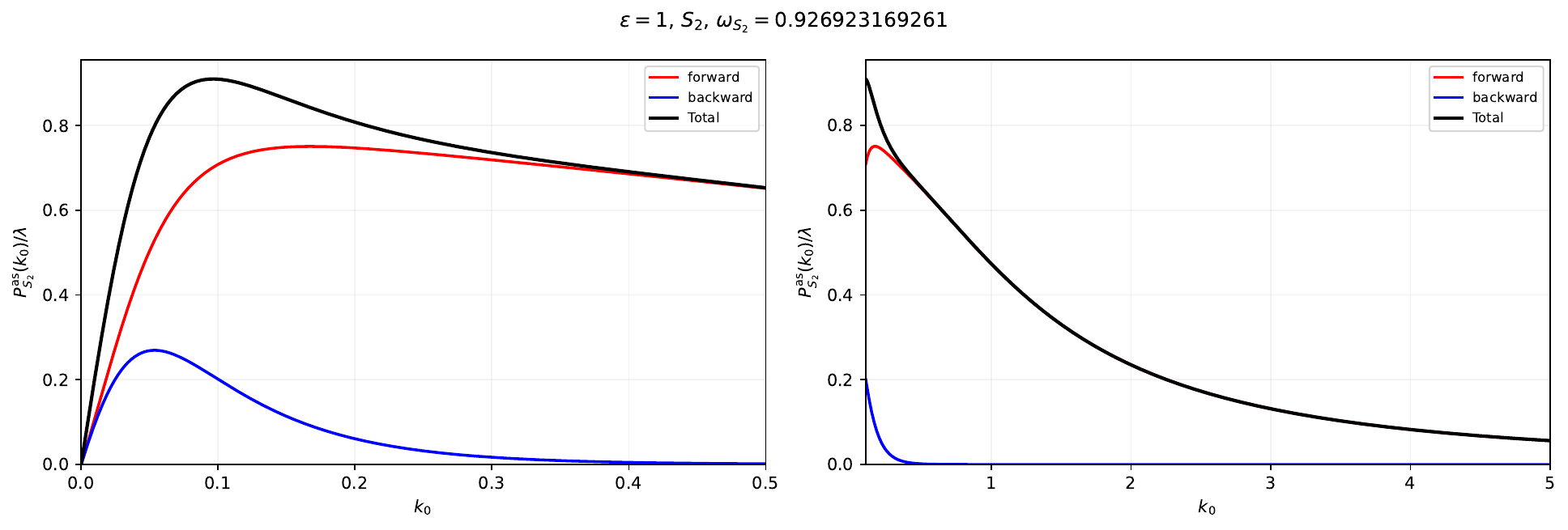}
        \caption{$S_2$}
        \label{fig:antistokes-eps1-S2}
    \end{subfigure}

    \caption{Anti-Stokes scattering probabilities
    $P_{S_n}^{\rm as}(k_0)/\lambda$ for the two
    internal modes of the CL kink at $\epsilon=1.0$:
    (a) $S_1$ and (b) $S_2$.}
    \label{fig:antistokes-eps1}
\end{figure}

The anti-Stokes scattering probabilities for $\epsilon=1$ are shown in
Fig.~\ref{fig:antistokes-eps1}. For this value of the deformation
parameter, the kink possesses two positive-frequency internal
modes. The upper and lower rows correspond to de-excitation of the first and
second internal modes, $S_1$ and $S_2$, respectively. For each mode, the
left panel shows the low-momentum region $0<k_0\leq0.5$, while the right
panel displays the same probability over the wider momentum interval
$0<k_0\leq5$. For both internal modes, the
backward contribution is appreciable only in the low-momentum region. It
increases initially, reaches a maximum at relatively small $k_0$, and
then decreases rapidly as the incident momentum increases. By contrast,
the forward contribution remains substantially larger over most of the
momentum range. Consequently, at moderate and large $k_0$ the total
probability becomes almost indistinguishable from the forward
contribution.

For both modes, the total probability decreases continuously at
sufficiently large incident momentum and tends toward zero as $k_0$
increases. The suppression of the backward contribution at large $k_0$
further indicates that anti-Stokes scattering becomes predominantly
forward at high incident momentum.


\newpage
\section{Remarks} 
\label{conl}

In this work, we have investigated quantum Stokes and anti-Stokes scattering of mesons from kinks in the parametric CL $\phi^6$ model.
The CL model provides a particularly useful setting for this problem because both the discrete fluctuation spectrum and the continuum scattering states depend continuously on the deformation parameter $\epsilon$. In contrast to the standard $\phi^4$ kink, the continuum fluctuation problem is generally reflective, while the number and frequencies of the localized internal modes increase as $\epsilon$ is
decreased. These properties allow the effects of internal-mode structure on quantum inelastic kink--meson scattering to be studied.

We first determined the fluctuation spectrum of the CL kink and identified the deformation-dependent internal modes lying below the continuum threshold. Each internal mode defines an independent Stokes channel, with a threshold fixed by its excitation frequency. Consequently, as $\epsilon$ decreases and additional internal modes enter the spectrum, the number of kinematically accessible inelastic channels increases. The corresponding transition probabilities depend not only on the available phase space, but also on the mode-dependent three-point overlap between the internal excitation and the incoming and outgoing continuum states. Because the continuum modes are reflective, the physical transition amplitude contains both incident and reflected components, whose relative magnitudes and phases can modify the resulting scattering probabilities. 

An important consistency check is provided by the large-$\epsilon$ limit. As $\epsilon\rightarrow\infty$, the CL model approaches the standard $\phi^4$ double-well theory, the continuum becomes reflectionless, and only the familiar $\phi^4$ shape mode remains. Our numerical Stokes and anti-Stokes probabilities in this regime reproduce the corresponding behavior of the $\phi^4$ kink, providing a direct
validation of the numerical implementation, see Figs.~\ref{fig:stokes-eps50} and \ref{fig:anti-stokes-epsilon-50}.

At finite $\epsilon$, the Stokes process can exhibit a qualitatively different threshold behavior from that of the exact reflectionless $\phi^4$ kink. In the absence of a threshold resonance, the low-momentum suppression of the continuum eigenfunctions leads to effective three-point vertices of order $q_{S_n}$, overcoming the inverse-momentum phase-space enhancement and yielding a Stokes scattering probability that vanishes at threshold. The even threshold resonance of the exact $\phi^4$ fluctuation operator, which becomes a shallow bound state at large but finite deformation, provides the spectral mechanism underlying the non-uniform recovery of the inverse-velocity enhancement as $\epsilon\to\infty$.


At smaller $\epsilon$, the increasing number of internal modes produces several inelastic channels with different thresholds and transition strengths, while the detailed probabilities depend on both the spatial structure of the localized modes and the reflective continuum. Backward scattering can be important near threshold but is generally suppressed as the incident momentum increases, so the forward contribution becomes dominant. Anti-Stokes scattering has no kinematic threshold and is strongly enhanced at low incoming momentum, with the backward component again rapidly decreasing at larger momentum. 

An interesting implication of these results is that Stokes and anti-Stokes scattering may be viewed as a form of spectroscopy of the kink. In principle, measurements of the transmitted and reflected meson spectra could be used to determine $\epsilon$ and reconstruct the stable bound-state spectrum of the kink, and anti-Stokes scattering can also determine just which shape modes were excited. This complements the connection found in \cite{Ogundipe} between elastic reflection features and unstable kink excitations, while that analysis probes unstable modes, the present inelastic processes provide access to stable localized excitations. This suggests a broader direction for future work in which meson--soliton scattering is used as a spectroscopic probe of localized quantum states. Beyond determining the stable bound-state spectra and excitation energies of kinks, analogous ideas could eventually be explored for more complicated solitons, including skyrmions in nuclear physics and Q-balls or monopoles in models of physics beyond the Standard Model.

\section* {Acknowledgements}

K.\@ O. and D.\@ S.\@ are supported by the Higher Education and Science Committee of MESCS RA, grant No. 25IRF/2-1C008. D.~S. would like to thank Hui Liu for valuable and fruitful discussions.

\end{document}